\documentclass[floatfix,
    reprint,
    superscriptaddress,
    amsmath,
    amssymb,
    aps,
    pra
]{revtex4-2}
\usepackage[dvipsnames]{xcolor}
\usepackage[dvipsnames]{xcolor}
\usepackage{physics}
\usepackage{amsmath}     
\usepackage{amssymb}     
\usepackage[version=4]{mhchem}
\usepackage{xcolor}
\usepackage{mhchem}      
\usepackage{graphicx}
\usepackage{dcolumn}
\usepackage{bm}
\usepackage[export]{adjustbox}
\usepackage{placeins}
\begin{document}
\preprint{APS/123-QED}

\title{Generation of High-Fidelity W-States and Qutrit Encoding for Quantum Key Distribution}%
\author{Abhishek Mandal}
\email{mandalabhi350@kgpian.iitkgp.ac.in}
\affiliation{Department of Physics, IIT Kharagpur, 721302, West Bengal, India}

\author{Joy Ghosh}
\affiliation{School of Nanoscience and Technology, IIT Kharagpur, 721302, West Bengal, India}

\author{Sougato Bose}
\affiliation{Department of Physics and Astronomy, University College London,Gower Street, WC1E 6BT London, United Kingdom}
\author{Maruthi Manoj Brundavanam}
\affiliation{Department of Physics, IIT Kharagpur, 721302, West Bengal, India}

\author{Shailendra K. Varshney}
\affiliation{Department of Electronics and Electrical Communication Engineering, IIT Kharagpur, 721302, West Bengal, India}

\begin{abstract}
High-dimensional quantum systems require W-class states and qutrits, which serve as essential resources for multipartite quantum information. This work shows that a controllable phase in an atom-coupled resonator system can prepare high-fidelity W states which can be applied to qutrit-encoded quantum key distribution schemes. Operating in the weak-driving limit, we demonstrate a genuine tripartite entangled state among the single-excitation superposition state via the Lindblad evolution. We further investigated the preparation of phase-targeted and weighted W-class states by optimizing the inter-cavity coupling strength, atom–cavity interaction, and coupling-induced phase difference. This shows a tunable pure qutrit that can be measured in four mutually unbiased bases under a realistic readout model. Additionally, we propose an interferometric detection scheme that maps the excitation onto accessible photonic modes, allowing the populations and coherences of the W state to be reconstructed from pairwise interference measurements. The maximum-likelihood tomography of the state results in a fidelity of 0.997 from 10³ copies per basis; ignoring readout errors biases the state. All six qutrit-BB84 states are generated from a single heralded state through phase modulation alone, and the key rates of 1.2 Mbit/s ideally and approximately 11 kbit/s at 20 dB ($\approx{100}$ km of fiber) are numerically obtained. Overall, the results demonstrate that phase-engineered coupling provides a flexible strategy for secure quantum communication over a traditional qubit-based approach.

\end{abstract}

\maketitle


\section{Introduction}
Multipartite entanglement is the fundamental resource for quantum communication~\cite{PhysRevApplied.17.034071}, quantum computation~\cite{DU2016105,PhysRevResearch.6.033155,PhysRevA.111.022434} and distributed quantum networks~\cite{PhysRevResearch.4.013153,oleynik2025entanglement}. Unlike bipartite entanglement, multipartite entanglement exhibits higher nonlocal correlations and enables enhanced implementation of scalable quantum protocols. Depending on their entanglement structure, multipartite states can be classified into several classes, including Greenberger–Horne–Zeilinger (GHZ), W, Dicke, cluster, and graph states~\cite{9gjk-rgql,PhysRevA.111.052624}. Each has distinct physical properties and applications~\cite{doi:10.1126/sciadv.adx4180,PhysRevA.111.033715,PhysRevA.73.033818,PhysRevLett.132.113402,PhysRevApplied.20.034036}. Consequently, the controlled generation and manipulation of multipartite entanglement remains a central challenge in cavity quantum electrodynamics (QED).

Among all these classes, the W state has received special attention due to its exceptional robustness to particle loss and decoherence~\cite{PhysRevA.82.052308,REN2023106954}. In contrast to GHZ states, whose entanglement is destroyed when a single constituent is lost, the W state preserves bipartite entanglement among the remaining subsystems. This robustness makes W states promising resources for quantum information, distributed quantum networks, and fault-tolerant quantum communication. Consequently, the deterministic generation of high-fidelity W states has attracted considerable attention in cavity quantum electrodynamics (QED) ~\cite{PhysRevA.73.014302,Li_2024}, superconducting circuits ~\cite{kang2016fast,PhysRevLett.126.253602} and integrated photonic systems~\cite{HEILMANN201596,PhysRevResearch.7.013288}.

Hybrid cavity-QED systems based on optical micro-resonators provide an attractive platform for quantum state engineering because of their strong light–matter interaction~\cite{tssz-6mdr}, high quality factors~\cite{Luo:11}, small mode volumes~\cite{Schonenberger:09}, and compatibility with integrated photonic technologies~\cite{On:26,Kikura2026}. Coupling a quantum emitter to optical micro-resonators enables coherent exchange of excitations between photons and matter, offering an efficient mechanism for generating and controlling non-classical states of light. Previous works have demonstrated that quantum states can be engineered by tailoring the atom–cavity coupling strength, cavity detuning, external driving, nonlinear interactions, or dissipative processes ~\cite {PhysRevA.93.012342}. The role of the inter-cavity coupling phase as a resource for engineering multipartite entanglement has remained largely unexplored.

Previous studies have primarily focused on controlling the Kerr nonlinearity, atom–cavity coupling strength, external driving fields, or dissipation to prepare multipartite entangled states~\cite{PhysRevLett.90.027903,pppt-nsp2,BENSEMHOUN2024129272}. However, a controllable coupling phase can fundamentally modify the hybrid atom–photon dynamics, thereby providing a promising mechanism for quantum state preparation without introducing additional control fields or complex pulse sequences. Most of these schemes focus on symmetric W-states through specific choices of couplings, pulse sequences, or dissipation. However, protocols like teleportation and superdense coding require a specific non-symmetric member of W-class states\cite{PhysRevA.74.062320}. A scheme that controls the weights and phases of W-class states independently still unexplored. Beyond two-state systems, three-state quantum systems, known as qutrits, provide a larger state space for encoding and processing quantum information~\cite{CavesMilburn2000}. In quantum key distribution protocols based on four mutually unbiased bases (MUBs), a qutrit can tolerate higher noise than qubits\cite{PhysRevLett.88.127901}. Qutrits have been realised with energy-time-entangled photons used in Bell-type tests~\cite{Thew2004}, and with superconducting transmons operated as three-level processors~\cite{Morvan2021}.

In this work, we show that both resources can be generated from the same physical platform in a driven, dissipative coupled-cavity QED system. Our model consists of two evanescently coupled cavities. A two-level atom is coupled to one of the cavities which is coherently and weakly driven. Simulation results reveal that the single excitation shared by the two cavity modes and the atomic modes forms a W-class state and qutrit. The population and relative phases are controlled by system parameters such as the inter-cavity coupling strength, the atom-cavity coupling, and the inter-cavity phase. Also, we propose a detection and verification scheme based on Raman mapping of the atomic excitation and measurement in four mutually unbiased bases. Under realistic detection imperfections, it certifies a pure qutrit. These results establish that phase-controlled coherent coupling provides an efficient route for generating a broad family of W-class states and qutrits. Our results offer a simple strategy for quantum state preparation in integrated photonic cavity-QED systems. 

The paper is organised as follows. Section~II introduces the model and the theoretical description. Section~III briefly 
defines the W-class family, its fidelity with a target state, and the entanglement
witness.Section~IV, we discuss the symmetric, phase-targeted and weighted W-class states. Section~V presents the interferometric detection scheme, and Sec.~VI the generation, sampling and reconstruction of the qutrit. In section~VII we have shown how qutrit can be useful for QKD.  Section~VIII concludes the whole work.

\section{Theoretical description}

The system of our choice is illustrated in Fig.~ 1, consisting of two coupled cavities that are sufficiently close so that their evanescent fields overlap via photon hopping with coupling strength $J$. A two-level atom interacts with cavity 1 through a Jaynes-Cummings-type interaction. The coupling strength between cavity 1 and the atom is represented as $g$. Also, an arbitrary relative phase $\Phi$ has been considered between both cavities. Experimentally, the coupling phase can be dynamically tuned using integrated electro-optic or thermo-optic phase shifters, which modifes the optical path via electrically or thermally induced changes in the refractive index ~\cite{dutt2024nonlinear,Wang:26}. Such phase engineering has become attractive in silicon photonics, lithium-niobate photonic circuits, and coupled whispering-gallery-mode resonators, enabling precise control of coherent photon transport, synthetic gauge fields, and nonreciprocal light propagation~\cite{Pan:22,Murai:22,hu2025integrated}. 
Cavity 1 is coherently driven by a pump field of driving amplitude $\Omega$.
The Hamiltonian of the system (at $\hbar=1$ ) can be written as 
\begin{eqnarray}
  \hat H &=& \textstyle\sum_{j=1,2}\omega_j\hat a_j^\dagger\hat a_j
  +\omega_a\hat\sigma_+\hat\sigma_-
  +g\big(\hat a_1^\dagger\hat\sigma_-+\hat a_1\hat\sigma_+\big)\nonumber\\
  && +\,J\big(e^{i\Phi}\hat a_1^\dagger\hat a_2+e^{-i\Phi}\hat a_2^\dagger\hat a_1\big)\nonumber\\
  && +\,\Omega\big(\hat a_1 e^{i\omega_d t}+\hat a_1^\dagger e^{-i\omega_d t}\big),
  \label{eq:Hlab}
\end{eqnarray}
Where $\omega_{1,2}$ are the frequencies of cavity 1 and cavity 2, respectively, and $\omega_{a}$ is the atomic transition frequency. $\hat a_j$ ($\hat a_j^\dagger$) is the bosonic annihilation (creation) operator, and
$\hat\sigma_\pm$ are the ladder operators of the two-level atom where  $\hat\sigma_-=\ket g\!\bra e$ and $\hat\sigma_+=\ket e\!\bra g$. Also, $\omega_{d}$is the driving frequency of the input field.

In the  rotating frame, the Hamiltonian is 
{\setlength{\arraycolsep}{1.5pt}
\begin{eqnarray}
  \hat H &=& \Delta_1\hat a_1^\dagger\hat a_1+\Delta_2\hat a_2^\dagger\hat a_2
  +\Delta_a\hat\sigma_+\hat\sigma_-\nonumber\\
  && +\,J\big(e^{i\Phi}\hat a_1^\dagger\hat a_2+e^{-i\Phi}\hat a_2^\dagger\hat a_1\big)\nonumber\\
  && +\,g\big(\hat a_1^\dagger\hat\sigma_-+\hat a_1\hat\sigma_+\big)
  +\Omega\big(\hat a_1+\hat a_1^\dagger\big)
  \label{eq:H}
\end{eqnarray}
Where $\Delta_{1,2} = \omega_{1,2}-\omega_d$ and $\Delta_a = \omega_a-\omega_d$ are the detunings of the cavities and the atom, respectively.

The open-system dynamics is governed by the Lindblad master equation
\begin{eqnarray}
\dot{\hat{\rho}} &=& -i[\hat{H},\hat{\rho}]
+\sum_{k=1}^{3}\gamma_k\,\mathcal{D}[\hat{O}_k]\hat{\rho},
\label{lindbald}
\end{eqnarray}
with the dissipation operator $\mathcal{D}[\hat{O}]\hat{\rho}= \hat{O}\hat{\rho}\hat{O}^{\dagger}
-\frac{1}{2}
\left\{\hat{O}^{\dagger}\hat{O},\hat{\rho}\right\}$, where the collapse operators are $\hat{O}_{1,2,3}
= \hat{a}_1,\hat{a}_2,\hat{\sigma}_-$. The optical linewidths (intrinsic and extrinsic losses) are $\gamma_1=\kappa_1, \gamma_2=\kappa_2$, and the atomic decay rate is $\gamma_3=\gamma$. In our calculations, we assume two cavities are identical and set $\kappa_1=\kappa_2=\kappa$.

The effective non-Hermitian Hamiltonian of the system is given by
{\setlength{\arraycolsep}{1.5pt}
\begin{eqnarray}
  \hat H_{\mathrm{eff}} &=& D_1\hat a_1^\dagger\hat a_1+D_2\hat a_2^\dagger\hat a_2
  +D_a\hat\sigma_+\hat\sigma_-\nonumber\\
  && +\,J\big(e^{i\Phi}\hat a_1^\dagger\hat a_2+e^{-i\Phi}\hat a_2^\dagger\hat a_1\big)\nonumber\\
  && +\,g\big(\hat a_1^\dagger\hat\sigma_-+\hat a_1\hat\sigma_+\big)
  +\Omega\big(\hat a_1+\hat a_1^\dagger\big).
  \label{eq:Heff}
\end{eqnarray}}
with the complex frequencies
\begin{eqnarray}
D_1 &=& \Delta_1-\frac{i\kappa}{2}, \quad
D_2 = \Delta_2-\frac{i\kappa}{2}, \quad
D_a = \Delta_a-\frac{i\gamma}{2}.
\end{eqnarray}
We consider the quantum state $|\psi\rangle$ expanded on the truncated two-photon excitation subspace, which can be written by the ansatz
 \begin{eqnarray}
|\psi\rangle &=& c_{00g}|00g\rangle + c_{10g}|10g\rangle + c_{01g}|01g\rangle \nonumber\\
             & & +\, c_{00e}|00e\rangle + c_{11g}|11g\rangle + c_{10e}|10e\rangle \nonumber\\
             & & +\, c_{01e}|01e\rangle + c_{20g}|20g\rangle + c_{02g}|02g\rangle .
\label{eq:ansatz}
\end{eqnarray}
Here, $c_{ijk}$ is the probability amplitude of the state $ |ijk\rangle$, $\ket{g}$ and $\ket e$ are the ground and excited states of the atom, respectively.
\begin{figure}
   \centering
    \includegraphics[width=\linewidth]{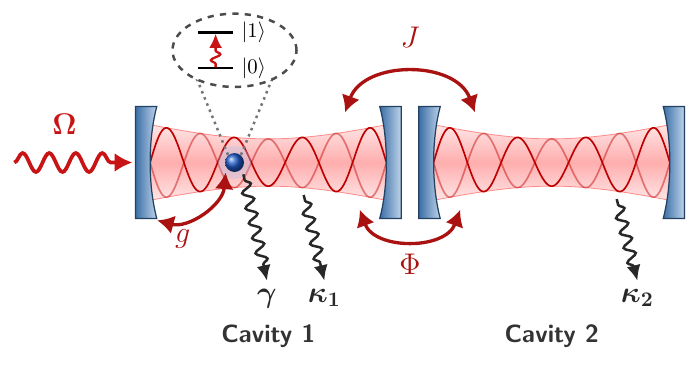}
   \caption{Schematic depicting two coupled optical cavities, where a two-level atom is placed in the first cavity. Symbols have their usual meaning. }
\end{figure}

In the  weak driving limit, $\Omega\ll\kappa$, the amplitude of a state
with $N$ excitations is of order $\Omega^N$ (Sec~S1 of the supplementary material ).
The vacuum amplitude is $c_{00g}=1-O(\Omega^2)$, the
single-excitation amplitudes are $O(\Omega)$ and the
two-excitation amplitudes are $O(\Omega^2)$.
We solve the full master equation numerically for the
experimentally feasible parameters
\cite{birnbaum2005photon,miller2005trapped}
$\kappa=2\pi\times20$~MHz,
$\gamma=2\pi\times5.2$~MHz,
$g=2\pi\times20$~MHz,
$J=2\pi\times10$~MHz,
$\Omega=0.18\kappa$ and
$\Delta_1=\Delta_2=0$, $\Delta_a=-\kappa$;
the resulting Fock-state populations are shown in
Fig.~2.
The populations of the two-excitation states are smaller than
those of the single-excitation states by a factor of order
$\Omega^2/\kappa^2$, therefore, Eq. (\ref{eq:ansatz}) can be approximated to
\begin{eqnarray}
\ket{\psi} &\simeq& \ket{00g}
+c_{10g}\ket{10g}
+c_{01g}\ket{01g}
+c_{00e}\ket{00e}.
\label{eq:reduced}
\end{eqnarray}
In the steady state, the amplitudes of the single-excitation states are stationary, i.e.
$\dot c_{10g}=\dot c_{01g}=\dot c_{00e}=0$.
In steady state, the equations of motion are

\begin{eqnarray}
D_1c_{10g}+Je^{i\Phi}c_{01g}+g\,c_{00e}
&=& -\Omega,
\label{eq:ss1}
\\
D_2c_{01g}+Je^{-i\Phi}c_{10g}
&=& 0,
\label{eq:ss2}
\\
D_ac_{00e}+g\,c_{10g}
&=& 0.
\label{eq:ss3}
\end{eqnarray}
At resonance, $\Delta_1=\Delta_2=0$, the solutions of the coefficients are
\begin{eqnarray}
c_{10g} &=&
\frac{\Omega}{
\dfrac{i\kappa}{2}
+\dfrac{2iJ^2}{\kappa}
+\dfrac{g^2}{\Delta_a-i\gamma/2}},
\nonumber\\
c_{01g} &=&
-\frac{2iJ}{\kappa}\,e^{-i\Phi}c_{10g},
\nonumber\\
c_{00e} &=&
-\frac{g}{\Delta_a-i\gamma/2}\,c_{10g}.
\label{eq:cres}
\end{eqnarray}
\section{General description of W states}
In general, the W state with different weights can be defined as, 
\begin{equation}
\begin{split}
|W\rangle = {} & \sqrt{t_1}\,|10g\rangle + \sqrt{t_2}\,e^{i\delta_1}|01g\rangle \\
& + \sqrt{t_3}\,e^{i\delta_2}|00e\rangle ,
\end{split}
\label{eq:Wstate}
\end{equation}
with the weights $t_p\geq0$, $\sum_p|t_p|=1$, and the relative
phases $\delta_1,\delta_2$. For the symmetric W state,
$t_p=1/3$ and $\delta_1=\delta_2=0$,
the three parties are equivalent. For nonzero weights, all
states of the family belong to the same class of tripartite
entanglement as the W state. The entanglement
shared by the three parties is characterised by the weights,
and the phases determine how the state is rotated within the
class. Based on this, we can distinguish W states in three cases: (i) the symmetric W state, (ii) the phase-targeted W state, and (iii) the weighted W class states.

Detecting exactly one excitation in the system, which we treat as an ideal projective post-selection, projects the steady state onto the single-excitation subspace. 
\begin{figure}
   \centering
    \includegraphics[width=\linewidth]{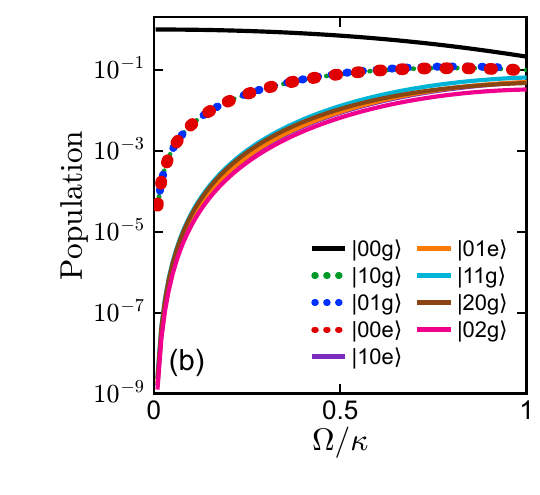}
   \caption {Steady-state populations of the Fock states in the ansatz of Eq.(6), obtained from the full Lindblad master equation, as a function of the normalised driving amplitude $\Omega/\kappa$. The parameters used for the numerical simulations as follows: $\kappa=2\pi\times20$~MHz,$\gamma=2\pi\times5.2$~MHz, $g=2\pi\times20$~MHz, $J=2\pi\times10$~MHz,
$\Delta_1=\Delta_2=0$ and $\Delta_a=-\kappa$. }
\end{figure}

Using equation (10), we can define a W-class family, whose weights and phases follow from the ratios of the amplitudes,
\begin{eqnarray}
  r_2 &=& \frac{c_{01g}}{c_{10g}}=-\frac{Je^{-i\Phi}}{D_2},
  \nonumber\\
  r_3 &=& \frac{c_{00e}}{c_{10g}}=-\frac{g}{D_a}.
  \label{eq:r}
\end{eqnarray}
The moduli of the ratios are given as $|r_2| = m_2=\frac{J}{|D_2|}$ and $|r_3| = m_3=\frac{g}{|D_a|}$.  The  state $\hat\rho_{\rm cond}$ has the populations and phases
\begin{eqnarray}
w_p&\equiv&\bra{p}\hat\rho_{\rm cond}\ket{p},\qquad
p=1,2,3,\nonumber\\
\ket{1}&=&\ket{10g},\quad\ket{2}=\ket{01g},\quad\ket{3}=\ket{00e},
\label{eq:wdef}
\end{eqnarray}
where $p$ labels the three components of the single-excitation state and $\sum_pw_p=1$. They are given by
\begin{eqnarray}
w_1&=&\frac{1}{1+m_2^2+m_3^2},\nonumber\\
w_2&=&m_2^2\,w_1,\qquad w_3=m_3^2\,w_1,\nonumber\\
\arg r_2&=&-\Phi-\frac{\pi}{2},\nonumber\\
\arg r_3&=&-\frac{\pi}{2}-\arctan\frac{2\Delta_a}{\gamma}.\label{eq:w}
\end{eqnarray}
The phase mismatches between the target and the heralded state are therefore
\begin{eqnarray}
\varepsilon_1&=&\delta_1-\arg r_2=\delta_1+\Phi+\frac{\pi}{2},\nonumber\\
\varepsilon_2&=&\delta_2-\arg r_3=\delta_2+\frac{\pi}{2}+\arctan\frac{2\Delta_a}{\gamma}.\label{eq:eps}
\end{eqnarray}
For $\delta_2=0$, $\varepsilon_2$ is the fixed atomic phase lag, with $\cos\varepsilon_2=-\Delta_a/|D_a|$.
 
\subsection{Fidelity with a target}
\label{sec:fidelity}
For a pure target state, the Uhlmann fidelity is given as
\begin{eqnarray}
\mathcal{F}&=&\left[\mathrm{Tr}\sqrt{\sqrt{\hat\rho_{\rm cond}}\,|W\rangle\langle W|\sqrt{\hat\rho_{\rm cond}}}\right]^2\nonumber\\
&=&\langle W|\hat\rho_{\rm cond}|W\rangle,\label{eq:Fdef}
\end{eqnarray}
where $\hat\rho_{\rm cond}$ is the heralded single-excitation state. For the state of Eqs.~(\ref{eq:r})--(\ref{eq:w}) and the target, with $\varepsilon_{1,2}$ from Eq.~(\ref{eq:eps}), this is
\begin{eqnarray}
\mathcal{F}&=&\left|\sqrt{t_1w_1}+\sqrt{t_2w_2}\,e^{-i\varepsilon_1}+\sqrt{t_3w_3}\,e^{-i\varepsilon_2}\right|^2,\label{eq:F}
\end{eqnarray}
Equation (17) shows that the fidelity is the squared length of the sum of three phasors, of lengths $\sqrt{t_pw_p}$, whose relative angles are the phase mismatches $\varepsilon_{1,2}$ between the target and heralded states. Expanding the modulus gives,
\begin{eqnarray}
\mathcal{F}&=&\sum_pt_pw_p+2\sqrt{t_1w_1t_2w_2}\cos\varepsilon_1+2\sqrt{t_1w_1t_3w_3}\cos\varepsilon_2\nonumber\\
&&+2\sqrt{t_2w_2t_3w_3}\cos(\varepsilon_1-\varepsilon_2).\label{eq:Fexp}
\end{eqnarray}
By the Cauchy--Schwarz inequality,
\begin{eqnarray}
\mathcal{F}&\le&\mathcal{F}_{\rm corr}=\Big(\sum_p\sqrt{t_pw_p}\Big)^2\le1,\label{eq:CS}
\end{eqnarray}
where $\mathcal{F}_{\rm corr}$ is the fidelity at zero phase mismatch. The fidelity therefore equals one if and only if the populations match the target weights, $ w_p = t_p$, and both phase mismatches vanish. The first condition fixes the couplings, $m_2^2=t_2/t_1$ and $m_3^2=t_3/t_1$; the second fixes $\Phi$ through $\varepsilon_1=0$ and, if it can be fulfilled, the atom detuning through $\varepsilon_2=0$. In terms of the ratios~(\ref{eq:r}) the same result reads
\begin{eqnarray}
\mathcal{F}&=&\frac{\left|\sqrt{t_1}+\sqrt{t_2}\,e^{-i\delta_1}r_2+\sqrt{t_3}\,e^{-i\delta_2}r_3\right|^2}{1+|r_2|^2+|r_3|^2},\label{eq:F20}
\end{eqnarray}
and for the symmetric W state
\begin{eqnarray}
\mathcal{F}&=&\frac{|1+r_2+r_3|^2}{3\left(1+|r_2|^2+|r_3|^2\right)}.\label{eq:F21}
\end{eqnarray}

\subsection{Entanglement and its certification}
The two-party concurrence of two of the subsystems, after tracing out the third, is
\begin{eqnarray}
C_{pq}&=&2\sqrt{w_pw_q},\nonumber\\
\sum_{p<q}C_{pq}^2&=&2\Big(1-\sum_pw_p^2\Big)\le\frac43,\label{eq:C}
\end{eqnarray}
which is maximal for equal weights. A state is genuinely tripartite entangled if its fidelity with the target exceeds the maximal overlap of a biseparable state with it,
\begin{eqnarray}
\mathcal{F}&>&\lambda_T=\max_p\max(t_p,1-t_p),\label{eq:lambda}
\end{eqnarray}
that is, if the witness $\mathcal W=\lambda_T-\mathcal{F}$ is negative\cite{PhysRevLett.118.110502,PhysRevResearch.7.013239}; $\lambda_T=2/3$ for the symmetric W state (Sec~S2 of the supplementary material).

\section{SPECIAL CASE A: TARGETED W state}
For the symmetric W state, $t_p=1/3$, $\delta_1=\delta_2=0$, equal populations $w_p=1/3$ require $m_2=m_3=1$. Under these conditions, the optimal values of the physical parameters will be 
\begin{eqnarray}
J&=&|D_2|,\qquad g=|D_a|,\nonumber\\
\Phi&=&-\frac{\pi}{2}.\label{eq:opt1}
\end{eqnarray}
\begin{figure*}
    \centering
    \includegraphics[width=\linewidth]{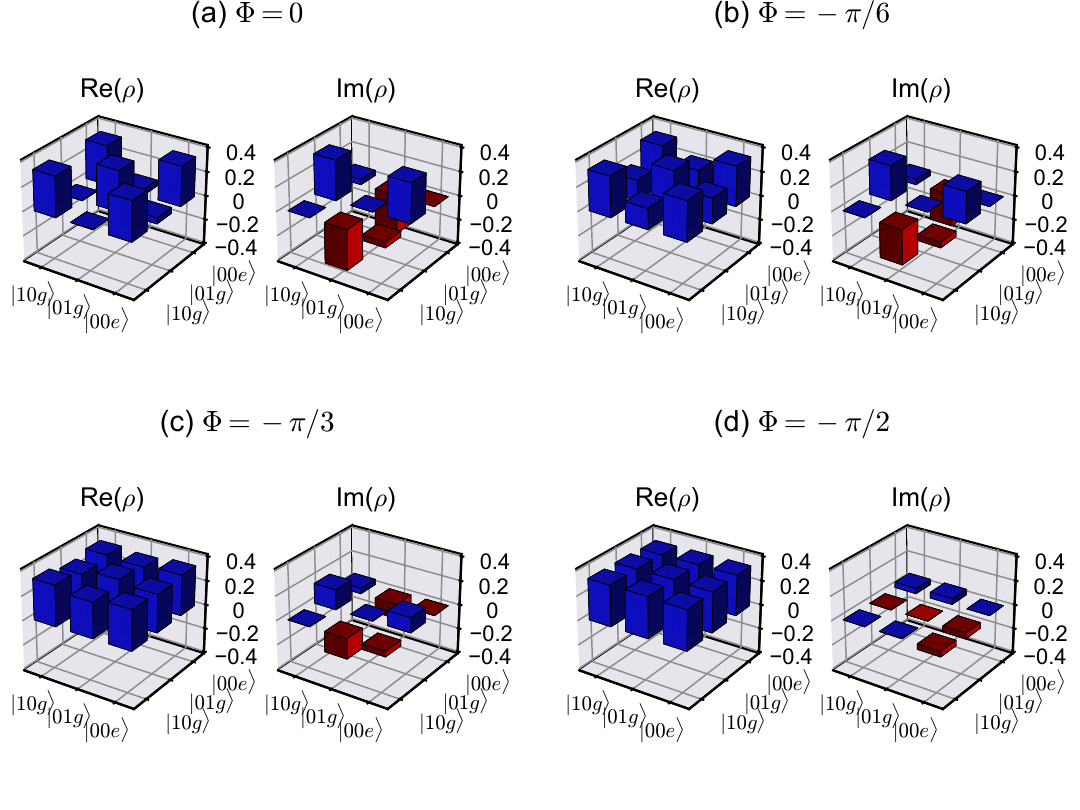}
    \caption{Quantum state tomography representation of the generated W state at coupling phases (a)$\Phi=0$, (b) $\Phi=-\pi/6$,(c)$\Phi=-\pi/3$ and (d)$\Phi=-\pi/2$ }
\end{figure*}
 which are close to the values $J=2\pi\times10$~MHz and $g=2\pi\times20$~MHz used for our numerical calculations. Including the atomic phase lag $\varepsilon_2$,  Eq.~(\ref{eq:F}) gives
\begin{eqnarray}
\mathcal{F}_A&=&\frac19\left|2+e^{-i\varepsilon_2}\right|^2\nonumber\\
&=&\frac{5+4\cos\varepsilon_2}{9}=\frac{5-4\Delta_a/|D_a|}{9},\label{eq:FA}
\end{eqnarray}
 For $\Delta_a>0$ one has $\cos\varepsilon_2<0$ and $\mathcal{F}_A<5/9$. For $\Delta_a<0$ the fidelity can be increased by shifting $\Phi$ so that $\varepsilon_1=\varepsilon_2/2$, i.e.\ cavity 2 compensates for half of the atomic phase lag. Maximizing Eq.~(\ref{eq:F}) over $J$, $g$ and $\Phi$ (Sec~S3 of the supplementary material) gives $g=|D_a|$ and
\begin{eqnarray}
\mathcal{F}_A^{*}&=&\frac{2+\cos\varepsilon_2}{3},\nonumber\\
J^{*}&=&\frac{|D_2|}{\cos(\varepsilon_2/2)},\nonumber\\
\Phi^{*}&=&-\frac{\pi}{2}+\frac{\varepsilon_2}{2}.\label{eq:opt3}
\end{eqnarray}
For $J=|D_2|$ and $g=|D_a|$, the fidelity as a function of the coupling phase is
\begin{eqnarray}
\mathcal{F}_A(\Phi)&=&\frac{3+2\cos\varepsilon_2+4\cos\frac{\varepsilon_2}{2}\cos(\Phi-\Phi^{*})}{9}.\label{eq:FAPhi}
\end{eqnarray}
\begin{figure}
    \centering
    \includegraphics[width=\linewidth]{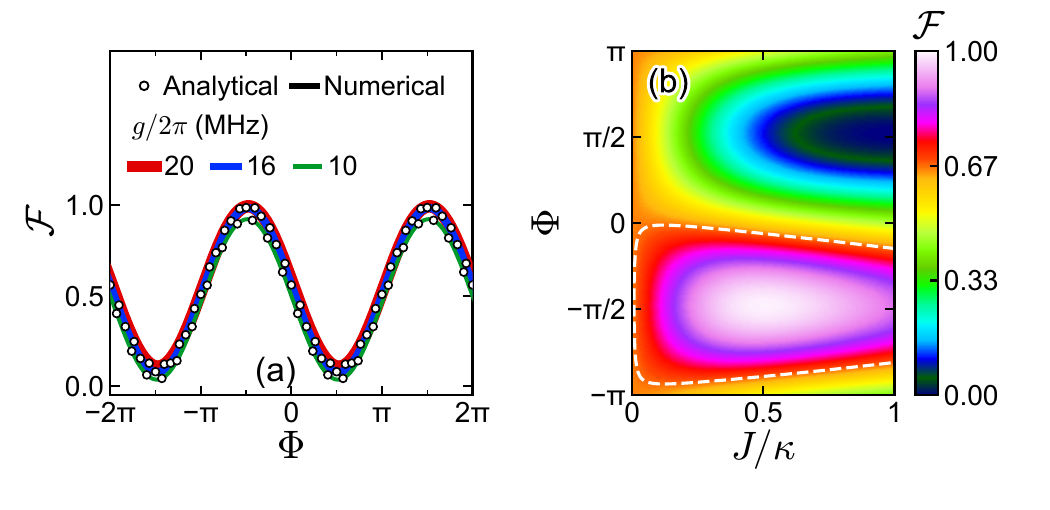}
    \caption{(a) W state fidelity as a function of inter-cavity coupling phase $\Phi$, (b) surface plot of fidelity as a function of inter-cavity coupling strength and $\Phi$. }
\end{figure}
Fig.~3 demonstrates the evolution of the reconstructed density matrix with the coupling phase $\Phi$. At $\Phi=0$, the generated W state exhibits appreciable coherence among the three basis states. But the imaginary off-diagonal components and unequal coherence amplitudes indicate incomplete phase matching, reducing the fidelity of the generated W state. When the phase is tuned to $\Phi=-\pi/6$, the phase-dependent coherent hopping progressively modifies the interference between the atom-mediated and cavity-mediated excitation pathways. Consequently, the real part of the density matrix becomes increasingly symmetric and approaches the characteristic structure of the target W state, while the residual imaginary coherences are gradually suppressed, thereby increasing fidelity. 
Figures 3(c) and (d) also represent the quantum state tomography of the reconstructed density matrix at large phase differences.
At $\Phi=-\pi/3$, the real part of the density matrix is almost identical to the structure of the ideal W state, with nearly equal populations distributed among the three basis states and significant off-diagonal coherence terms. However, small deviations from the target state remain, particularly in the coherence amplitudes. The imaginary part still exhibits finite off-diagonal elements, indicating that residual phase differences persist between the atom-mediated and photon-hopping excitation pathways. At the optimal phase $\Phi=-\pi/2$, the real part is nearly identical to that of the ideal W-state density matrix, with balanced populations and uniformly distributed coherences among all three basis states. More importantly, the imaginary components are significantly suppressed, leaving only negligible residual contributions. This reduction in the imaginary part indicates that the relative phases among the excitation pathways enable the hybrid atom–photon system to closely realize the desired symmetric superposition. Consequently, the fidelity reaches 0.9915, demonstrating near-perfect preparation of the W state. For numerical calculations, we have used the same parameters as for plotting the Fock state population.

Figure 4(a) shows the dependence of the W-state fidelity on the inter-cavity coupling phase $\Phi$.  The fidelity exhibits a clear $2\pi$-periodic modulation, reflecting the phase-dependent quantum interference introduced by the complex inter-cavity coupling. Near $\Phi=-\pi/2$ (and $3\pi/2$), the three components are in phase, which
yields near-unity fidelity, whereas near $\Phi=\pi/2$ (and $-3\pi/2$) the
cavity-2 component has the opposite phase and the fidelity drops. These results identify the coupling phase as a key control parameter for  W-state generation.

Similarly, from Fig.~4(b), we observe that when the inter-cavity coupling is weak and the phase is far from the optimal value of $-\pi/2$, the quantum interference is incomplete; as a result, the fidelity is low. But at sufficient coupling strength and $\Phi=-\pi/2$, strong quantum interference creates a high-fidelity W state. Initially, the excitation is mainly localized in cavity 1. The inter-cavity coupling J allows this excitation to hop coherently between the two cavities, while the atom-cavity coupling g exchanges the excitation between the atom and cavity 1. Together, these processes redistribute a single excitation among the three subsystems. When J is small, photon hopping is slow, excitation remains localized, and the amplitudes of $|10g\rangle,|01g\rangle,|00e\rangle$become unequal. As J increases, coherent hopping becomes faster, excitation is more efficiently delocalized, and the three probability amplitudes become nearly equal, forming a high-fidelity W state. 

\begin{figure}
    \centering
    \includegraphics[width=\linewidth]{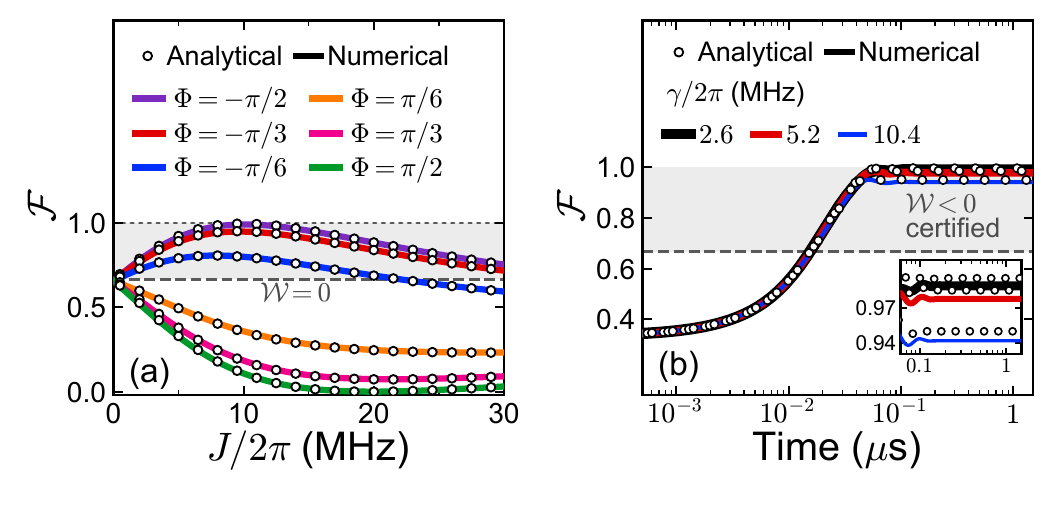}
    \caption{(a) Dependence of the  W-state fidelity on the inter-cavity coupling strength $J$ for various coupling phases.(b) Time evolution of W-state fidelity for different atomic decay rates; the inset magnifies the steady state. In both panels the dashed line marks the witness threshold $\mathcal{F}=2/3$; in the grey shaded region $\mathcal{W}=2/3-\mathcal{F}<0$ certifies genuine tripartite entanglement }
\end{figure}

Fig.~5(a) demonstrates the steady-state W-state fidelity as a function of the inter-cavity coupling strength for different coupling phases. The fidelity exhibits a pronounced phase dependence, which reveals that the coupling phase governs the destructive interference between atom-mediated and photon-hopping excitation pathways. At $\Phi =-\pi/2$  near-unity fidelity is achieved over an optimal range of coupling strengths, indicating that this phase establishes the most favorable balance between coherent excitation transfer and population redistribution. These results identify the inter-cavity coupling phase as a key control parameter for engineering high-fidelity W states. However, for large values of $J$, the fidelity decreases. For W state preparation, we need balanced excitation sharing between the subsystems. An appropriate inter-cavity coupling generates coherent delocalization of the single excitation among the atom and the two cavities. When $J$ becomes too large, the photon-hopping dynamics dominate the atom-cavity interaction, disrupting the balance among the three subsystems and reducing the W-state fidelity.
 Fig.~5(b) shows the evolution of the W-state fidelity as a function of the atomic spontaneous emission rate. Increasing the atomic decay rate slightly decreases the fidelity, as spontaneous emission introduces dissipation. The fidelity remains above 0.95 even for the largest decay rate considered, demonstrating that the proposed state-generation protocol is highly robust against dissipation. The excellent agreement between the analytical results and numerical results using QuTiP\cite{QuTiP5} confirms the validity of the analytical model over the full dynamical evolution. The fidelity exceeds the witness threshold $\mathcal{F}=2/3$, i.e.\ $\mathcal{W}<0$, after about $20$~ns, certifying genuine tripartite entanglement, whereas for $\Phi=\pi/6$, $\pi/3$ and $\pi/2$ the steady state never enters the certified region in  Fig.~5(a).

\subsection{Special case B:Phase-targeted W state}
\label{sec:caseB}
The phase-targeted state has equal weights, $t_p=1/3$, and prescribed phases $\delta_1,\delta_2$. With $m_2=m_3=1$, Eq.~(\ref{eq:F}) gives, for arbitrary phase mismatches $\varepsilon_{1,2}$ (which generalizes Eq.~(\ref{eq:FA})),
\begin{eqnarray}
\mathcal{F}_B&=&\frac19\left|1+e^{-i\varepsilon_1}+e^{-i\varepsilon_2}\right|^2\nonumber\\
&=&\frac{3+2\cos\varepsilon_2+4\cos\frac{\varepsilon_2}{2}\cos\left(\varepsilon_1-\frac{\varepsilon_2}{2}\right)}{9}.\label{eq:FB}
\end{eqnarray}
Since $\varepsilon_1$ depends linearly on $\Phi$ [Eq.~(\ref{eq:eps})], every phase $\delta_1$ is reached with the same fidelity by shifting the coupling phase so that $\varepsilon_1=\varepsilon_2/2$,
\begin{eqnarray}
\Phi^{*}&=&-\delta_1-\frac{\pi}{2}+\frac{\varepsilon_2}{2},\nonumber\\
\mathcal{F}_B^{*}&=&\frac{2+\cos\varepsilon_2}{3},\label{eq:FBopt}
\end{eqnarray}
with $g=|D_a|$ and $J^{*}=|D_2|/\cos(\varepsilon_2/2)$ (Sec~S3 of the supplementary material). The phase $\delta_2$ of the atom cannot be set by $\Phi$ and enters only through $\varepsilon_2$ Eq.~(\ref{eq:eps}). The mismatch $\varepsilon_2$ vanishes, and $\mathcal{F}_B=1$ at leading order, for
\begin{eqnarray}
\Delta_a^{*}&=&\frac{\gamma}{2}\cot\delta_2,\nonumber\\
g^{*}&=&\frac{\gamma/2}{|\sin\delta_2|},\qquad\delta_2\in(-\pi,0),\label{eq:atomtune}
\end{eqnarray}
\begin{figure}
    \centering
    \includegraphics[width=\linewidth]{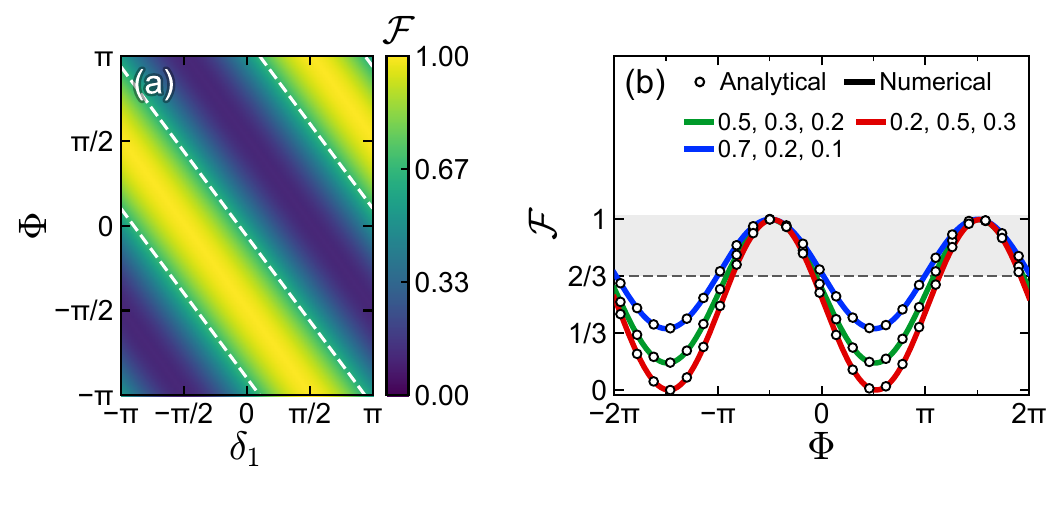}
    \caption{(a) Fidelity of the phase-targeted W state (equal weights $t_p=1/3$) as a function of the target phase $\delta_1$ and the coupling phase $\Phi$; inside the dashed contours $\mathcal{F}>2/3$. (b) Fidelity of weighted W-class states with target weights $(t_1,t_2,t_3)=(0.5,0.3,0.2)$, $(0.7,0.2,0.1)$ and $(0.2,0.5,0.3)$ as a function of $\Phi$, with $J$ and $g$ set by Eq.~(\ref{eq:Wcond})}
\end{figure}
so that every atomic phase in $(-\pi,0)$ is reached by choosing the atom detuning and the coupling. For $\Delta_a=-\kappa$ the mismatch vanishes for $\delta_2=-\arctan[\gamma/(2\kappa)]$, and for the target with $\delta_2=0$ the fidelity will be
\begin{eqnarray}
\mathcal{F}_B^{*}&=&0.9972.\label{eq:FBnum}
\end{eqnarray}

 Figure~6.(a) shows the fidelity $\mathcal{F}$ as a function of the target phase $\delta_1$ and the coupling phase $\Phi$. The region of high fidelity forms a diagonal stripe, which shows that $\mathcal{F}$ depends only on the combination $\Phi$ and $\delta_1$ and that the optimal coupling phase follows the target phase linearly, $\Phi_{\rm opt}=-\delta_1-\pi/2$ (mod $2\pi$); for $\delta_1=0$ this recovers $\Phi=-\pi/2$. The parallel dark stripes ($\mathcal{F}\approx0.11$) correspond to the state
with the opposite relative phase. The dashed contours mark $\mathcal{F}=2/3$, and inside them the state is certified as a genuinely tripartite entangled state.
 
 Figure~6 (b) demonstrates how the fidelity of the weighted W-class states with their targets is controlled by the coupling phase and by the hopping strength. At $\Phi=-\pi/2$ (mod $2\pi$), the cavity-2 phasor is aligned with that of cavity 1 and interferes constructively, which gives high fidelity. At $\Phi=+\pi/2$, the cavity-2 component is out of phase with cavity-1, and the excitation pathways interfere destructively, $\mathcal F=|t_1-t_2+t_3e^{-i\varepsilon_2}|^2$, which is $0.16$, $0.36$ and almost zero for the three weights. The minimum vanishes when the weight of cavity~2 equals the sum of the weights of the other two parties, as for $(0.2,0.5,0.3)$, and it is therefore deepest for the target with the largest cavity-2 weight. 
\subsection{ Special case C: Weighted W-class state}
\label{sec:caseC}
For unequal target weights, the populations of the heralded state are matched to the weights, $w_p=t_p$, that is, $m_2^2=t_2/t_1$ and $m_3^2=t_3/t_1$, which gives
\begin{eqnarray}
J&=&\sqrt{\frac{t_2}{t_1}}\,|D_2|,\nonumber\\
g&=&\sqrt{\frac{t_3}{t_1}}\,|D_a|,\nonumber\\
\Phi&=&-\delta_1-\frac{\pi}{2}.\label{eq:Wcond}
\end{eqnarray}
With $w_p=t_p$ the lengths of the phasors in Eq.~(\ref{eq:F}) are $t_p$, and for $\varepsilon_1=0$
\begin{eqnarray}
\mathcal{F}_C&=&\left|t_1+t_2+t_3e^{-i\varepsilon_2}\right|^2\nonumber\\
&=&1-2t_3(1-t_3)\left(1-\cos\varepsilon_2\right).\label{eq:FC}
\end{eqnarray}
The infidelity is controlled by the atom-weight $t_3$ and the atomic phase mismatch: it vanishes for $t_3\to0$ and $t_3\to1$, and is largest for $t_3=1/2$. For $\delta_2=0$, $\varepsilon_2$ is the atomic phase lag, and Eq.~(\ref{eq:FC}) reduces to Eq.~(\ref{eq:FA}) at $t_p=1/3$. For the target $(0.5,0.3,0.2)$, the numerically computed 
 fidelity is 0.9947. The exact optimum over $g$, and the conditions under which a weighted target will be certified for the specific parameters, are given in Sec~S4 of the supplementary material.

    \section{DETECTION AND VERIFICATION SCHEME }
    \begin{figure}
    \centering
    \includegraphics[width=\linewidth]{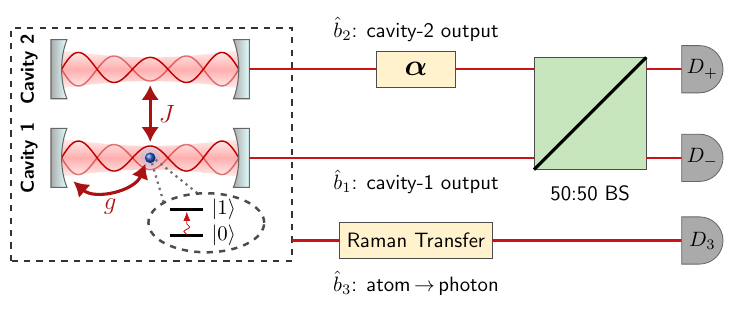}
    \caption{Proposed setup for the detection and verification of the W state. }
\end{figure}
The heralded state is generated inside the dashed box as shown in Fig.~7. The two coupled cavities (hopping $J$, coupling phase $\Phi$) and the atom (coupling $g$ to cavity 1) carry the three amplitudes of the W-type state, $|10g\rangle$, $|01g\rangle$ and $|00e\rangle$; $J$ and $g$ set their weights and $\Phi$ sets their relative phase. To verify the state, there is one output channel per amplitude. Outputs $\hat b_1,\hat b_2$ are the generated fields of cavities~1 and~2. A photon in $\hat b_p$ means that the excitation was in site $p$. Raman transfer\cite{Kuhn2002} converts the atomic excitation $|e\rangle$ into a propagating photon in $\hat b_3$, so that all three components are accessible to photodetectors. Its fixed phase is calibrated once and absorbed into the phase shifter $\alpha$.
 $\alpha$ sets a known relative phase between $\hat b_1$ and $\hat b_2$. It is the reference against which the coherence between the two components is measured. The 50:50 beam splitter removes the which-path information between $\hat b_1$ and $\hat b_2$ and thereby turns their coherence into an intensity difference between $D_{+}$ and $D_{-}$.Detectors. $D_\pm$ record the interference (coherence), whereas $D_3$ detects the atomic photon directly (population). A single click in one detection window heralds the single-excitation subspace. The other two pairs, $(1,3)$ and $(2,3)$, are measured by sending $\hat b_3$ together with $\hat b_1$ or $\hat b_2$ to the beam splitter and the remaining output to $D_3$, i.e.\ by re-routing the same setup.

 Under weak driving, the post-selected output is a single photon shared by the three modes,
\begin{eqnarray}
\rho_{\rm out}&=&\sum_{p,q=1}^{3}R_{pq}\,|1_p\rangle\langle 1_q|,
\qquad R_{pq}=\langle p|\rho|q\rangle ,
\label{eq:rout}
\end{eqnarray}
with $|1\rangle=|10g\rangle$, $|2\rangle=|01g\rangle$, $|3\rangle=|00e\rangle$ and unit trace. For a pair $(p,q)$ sent to the beam splitter, with $r$ the remaining mode, the click probabilities are
\begin{eqnarray}
P_{\pm}^{pq}(\alpha)&=&\tfrac12\left(R_{pp}+R_{qq}\right)\pm\mathrm{Re}\!\left(e^{-i\alpha}R_{pq}\right)\nonumber\\
&=&\tfrac12\left(R_{pp}+R_{qq}\right)\pm|R_{pq}|\cos(\alpha-\beta_{pq}),\nonumber\\
P_{3}&=&R_{rr},\qquad \beta_{pq}=\arg R_{pq}.
\label{eq:fringe}
\end{eqnarray}
Populations are read from $P_3$ in the three-pair settings, and the coherences from two phases,
\begin{eqnarray}
\mathrm{Re}\,R_{pq}&=&\tfrac12\left[P_+^{pq}-P_-^{pq}\right]_{\alpha=0},\nonumber\\
\mathrm{Im}\,R_{pq}&=&\tfrac12\left[P_+^{pq}-P_-^{pq}\right]_{\alpha=\pi/2}.
\label{eq:readout}
\end{eqnarray}
For the target state $|W\rangle=(|1\rangle+|2\rangle+|3\rangle)/\sqrt3$ one expects $R_{pq}=1/3$ for all $p,q$, hence full-contrast fringes $P_\pm^{pq}=\tfrac13(1\pm\cos\alpha)$ with vanishing fringe phases, $\beta_{pq}=0$.

Now, witnesses follow directly from Eq.~(\ref{eq:readout}):
\begin{eqnarray}
\mathcal{F}&=&\langle W|R|W\rangle=\frac13\Big(1+2\sum_{p<q}{\rm Re}\,R_{pq}\Big),\nonumber\\
\mathcal{W}&=&\frac23-\mathcal{F}.
\label{eq:witness}
\end{eqnarray}
Since no biseparable state overlaps with $|W\rangle$ by more than $2/3$, $\mathcal{W}<0$ certifies genuine tripartite entanglement.
\begin{figure}
    \centering
    \includegraphics[width=\linewidth]{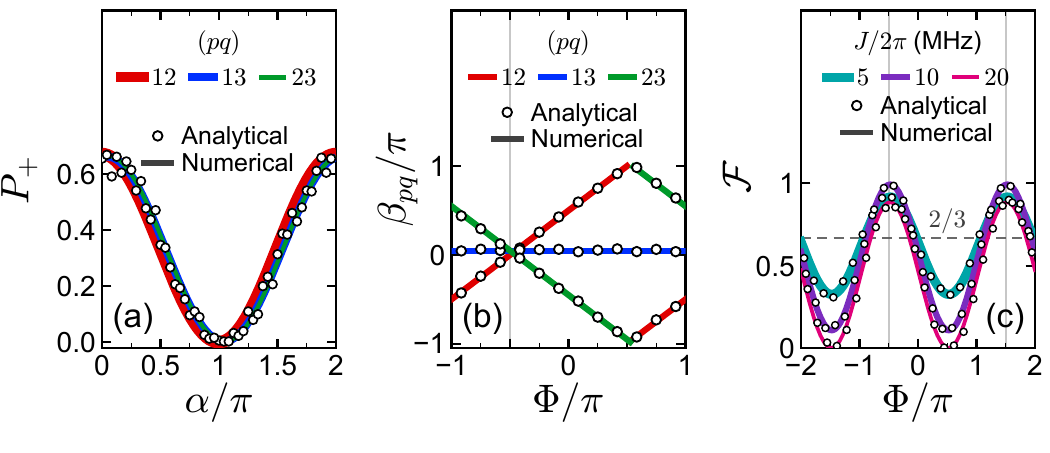}
    \caption{ Detection and verification of W state.(a) Interference fringes at $\Phi=-\pi/2$ for the three pairs.(b)Fringe phases $\beta_{pq}$ vs $\Phi$.(c) Variation of fidelity with the coupling phase $\Phi$ for different coupling strength J.  }
    \end{figure}
 Figure~10(a) shows the interferometric fringes for the three pairs of branches $(pq)=12,13,23$ at the optimal phase $\Phi=-\pi/2$. Recombining the branches $p$ and $q$ with a controllable phase $\alpha$ gives the output probability $P_{+}^{pq}(\alpha)=\tfrac12(R_{pp}+R_{qq})+|R_{pq}|\cos(\alpha-\beta_{pq})$. Its offset is the mean population of the two branches, the amplitude is the coherence $|R_{pq}|$, and its shift is the coherence phase $\beta_{pq}$. All three fringes are deep, with maxima near $0.67$ and minima near zero, and nearly coincide with a common minimum at $\alpha=\pi$. Hence the three branches carry nearly equal weight, their coherences are close to the maximal value $1/3$, and their phases are aligned to($\beta_{pq}\simeq0$), as required for the W state.

Fig.~8(b) shows the fringe
phases as the coupling phase is varied. The cavity-2 component is populated
only through the hopping, which imprints $e^{-i\Phi}$, so $\beta_{12}$
follows $\Phi$ with unit slope. The atom is excited by cavity 1 alone, so
$\beta_{13}$ stays fixed at the atomic phase lag ($\approx8^\circ$), and
$\beta_{23}=\beta_{13}-\beta_{12}$ closes the triangle of phases. The unit
slope involves only phase differences; it is therefore a calibration-free
signature that $\Phi$ controls the relative phase of the state. All three
phases vanish near $\Phi=-\pi/2$, where the W state is formed.

Figure~8(c) shows the fidelity as a function of the coupling phase $\Phi$ over two periods, for three couplings $J/2\pi=5,\,10,\,20$~MHz.  $\mathcal{F}$ is $2\pi$-periodic, it depends on the phases $\beta_{pq}$ of the coherences, while their magnitudes $|R_{pq}|$ are fixed by the dynamics. All curves peak at $\Phi=-\pi/2$ (mod $2\pi$), where the three coherences are in phase, and fall to a minimum half a period away. The dashed line marks the witness $\mathcal{F}=2/3$, above which the state is genuinely tripartite entangled and confirms the occurence of W state.

\section{Use as qutrit: generation, sampling and reconstruction}
\label{sec:qutrit}

\subsection{Generation and characterization}
Consider the quantum states as, $\ket{1}\equiv\ket{10g}$, $\ket{2}\equiv\ket{01g}$ and $\ket{3}\equiv\ket{00e}$, and therefore defines a qutrit encoded in three modes, the two photonic mode  (cavity fields) and the atomic mode. We write its component in the standard form\cite{Goyal2016,CavesMilburn2000}
\begin{equation}
  \ket{\psi}=\sin\chi\cos\frac{\theta}{2}\ket{1}+\sin\chi\sin\frac{\theta}{2}\,e^{i\varphi}\ket{2}+\cos\chi\, e^{i\varphi'}\ket{3},
  \label{eq:qutrit}
\end{equation}
where $\theta$ sets the balance between the two cavities, $\chi$ the weight of the atom, and $\varphi$, $\varphi'$ the phases of the cavity-2 and atom relative to cavity~1. In the weak-drive limit the amplitude ratios $r_2=-Je^{-i\Phi}/(\Delta_2-i\kappa/2)$ and $r_3=-g/(\Delta_a-i\gamma/2)$ give, in resonance $\Delta_2=0$ gives,
\begin{eqnarray}
  \theta&=&2\arctan\frac{2J}{\kappa},\qquad
  \cos\chi=\frac{m_3}{\sqrt{1+m_2^2+m_3^2}},\nonumber\\
  \varphi&=&-\Phi-\frac{\pi}{2},\qquad
  \varphi'=-\frac{\pi}{2}-\arctan\frac{2\Delta_a}{\gamma},
  \label{eq:angles}
\end{eqnarray}
with $m_2=2J/\kappa$ and $m_3=g/|\Delta_a-i\gamma/2|$. SO, $J$ controls $\theta$, $g$ controls $\chi$,  and the hopping phase $\Phi$ sets $\varphi$, and the atomic detuning sets $\varphi'$.
\begin{figure}
\centering
\includegraphics[width=\linewidth]{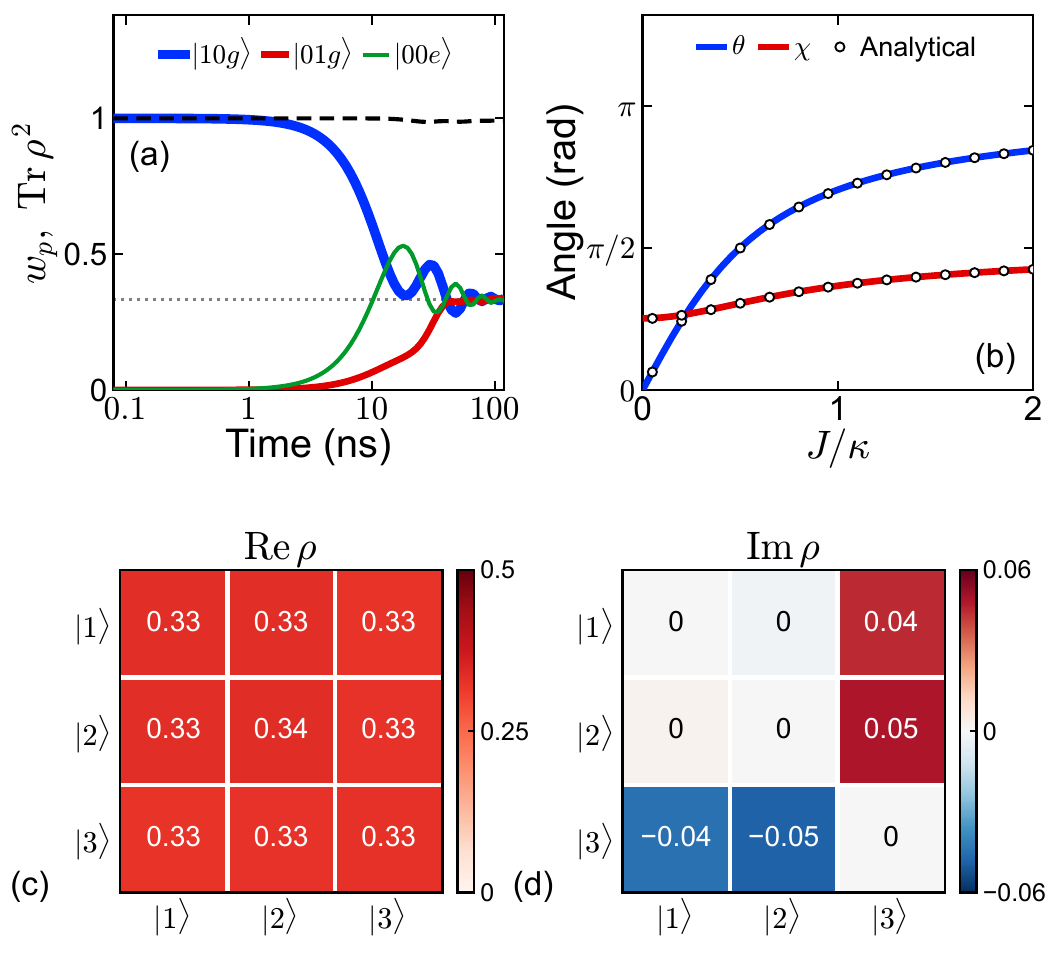}
\caption{Generation of the qutrit. (a) Populations $w_p$ of the heralded state (solid) and its purity $\mathrm{Tr}\,\hat\rho^2$ (dashed) as functions of time. (b) Angles $\theta$ and $\chi$ of the steady state as functions of $J/\kappa$. (c) Real and (d) imaginary parts of the steady-state density matrix in the basis state }
\label{fig:q1}
\end{figure}

Figure~9 demonstrates how the qutrit is generated. When the drive is switched on, the excitation is first entirely in cavity~1, so that $\theta=0$ and $\chi=\pi/2$. It is then transferred to the atom, which transiently increases to a population of about $0.5$, and then more slowly to cavity~2, as shown in Figure~9(a). The state reaches $90\%$ of its final target with $\ket{W}$ after about $21$~ns and is stationary after about $50$~ns. Its purity remains close to unity throughout the entire evolution. The steady-state density matrix in Figure~9 (c),(d) has populations $(0.335,\,0.336,\,0.329)$ and nearly maximal coherences. the only imaginary parts, $\pm0.04$--$0.05$, belong to the atomic coherences and encode $\varphi'$. The corresponding angles are $\chi=0.960$, $\theta=1.575\simeq\pi/2$, $\varphi=0.008$ and $\varphi'=-0.138$~rad.

\subsection{Detection scheme and sampling}
To sample the qutrit we measure it in the four mutually unbiased bases (MUBs)\cite{Ivanovic1981,WoottersFields1989} of a three-level system: the computational basis $B_0=\{\ket1,\ket2,\ket3\}$ and the three bases $B_{b+1}$ ($b=0,1,2$) with vectors $\ket{\psi^{(b)}_j}=3^{-1/2}\sum_{n}\omega^{bn^2+jn}\ket{n}$, $\omega=e^{2\pi i/3}$. The symmetric state $\ket{W}$ is the first vector of $B_1$. 
\begin{figure}
\centering
\includegraphics[width=\linewidth]{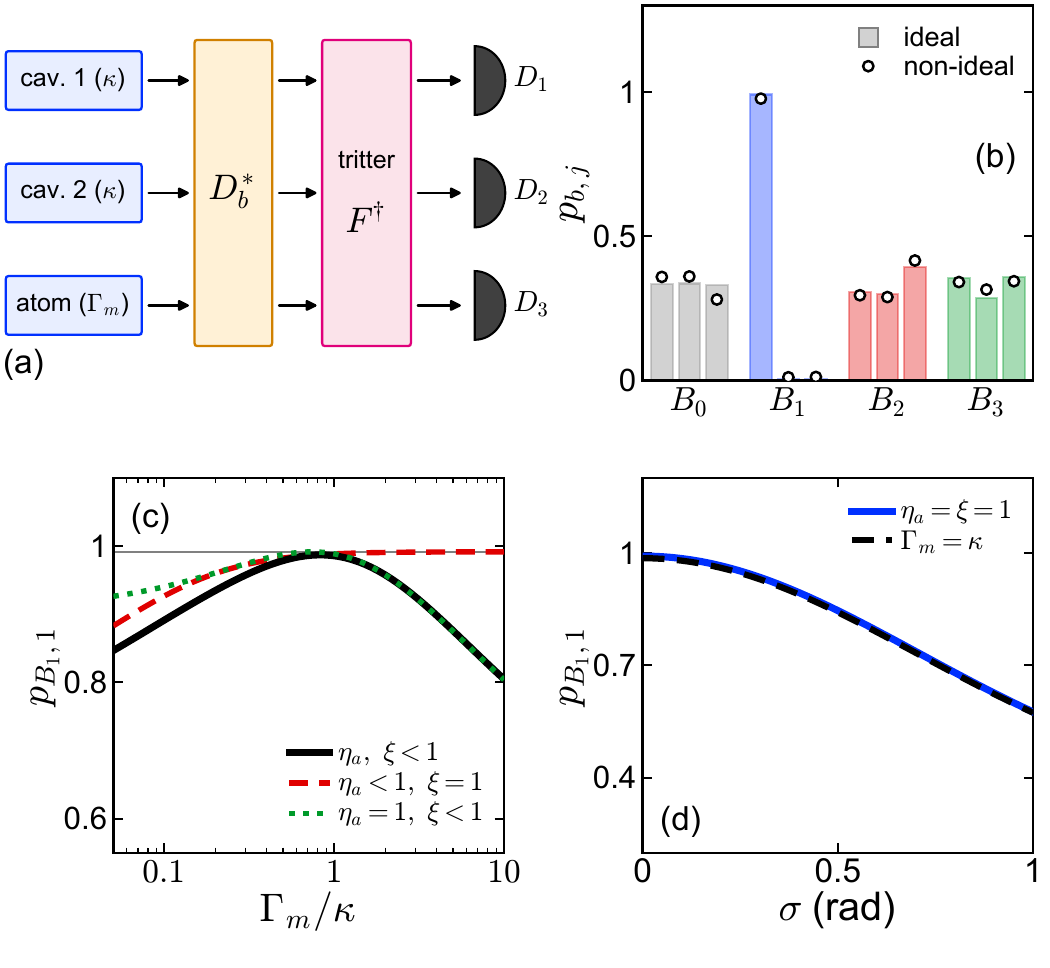}
\caption{Detection scheme for the qutrit. (a) The cavity photons and the atomic excitation, mapped to a photon by a Raman transfer at rate $\Gamma_m$, pass through basis-dependent phase shifters $D_b^*$ and a tritter $F^\dagger$ before detection. (b) Outcome probabilities $p_{b,j}$ in the four MUBs for ideal detection (bars) and non-ideal detection (circles; $\Gamma_m=\kappa$, $\sigma=0.1$~rad, $p_d=10^{-3}$). (c) $p_{B_1,1}$ as a function of $\Gamma_m/\kappa$ with both mapping loss and mode mismatch ($\eta_a,\xi<1$), with mapping loss only ($\eta_a<1$, $\xi=1$) and with mismatch only ($\eta_a=1$, $\xi<1$). (d) $p_{B_1,1}$ as a function of the phase noise $\sigma$ for perfect mapping ($\eta_a=\xi=1$) and for $\Gamma_m=\kappa$ }
\label{fig:q2b}
\end{figure}


Figure~10(a) shows the detection scheme. After the drive and the couplings $J$ and $g$ are switched off, the two cavity photons exit through the cavity outputs with amplitudes $\sqrt{\kappa}\,e^{-\kappa t/2}$. The atomic excitation is mapped onto a third optical mode by a Raman transfer at rate $\Gamma_m$, while the atom decays at rate $\gamma$; this gives a mapping efficiency $\eta_a=\Gamma_m/(\Gamma_m+\gamma)$ and an overlap $\xi=2\sqrt{\kappa(\Gamma_m+\gamma)}/(\kappa+\Gamma_m+\gamma)$ between the atomic and cavity modes. The basis $B_{b+1}$ is selected by phase shifters $D_b^*=\mathrm{diag}(\omega^{-bn^2})$ followed by a three-port interferometer\cite{Zukowski1997,Reck1994} (tritter) $F^\dagger$, and $B_0$ by direct detection. For time-integrating detectors the click probabilities are
\begin{equation}
  q_{b,k}\propto\sum_{i,j}U^{(b)}_{ki}U^{(b)*}_{kj}\,\rho_{ij}\sqrt{\eta_i\eta_j}\,\xi_{ij}\,e^{-\sigma^2(1-\delta_{ij})}+p_d,
  \label{eq:clicks}
\end{equation}
normalized to one click, where $U^{(b)}$ is the unitary of basis $b$, $\eta=(1,1,\eta_a)$, $\xi_{ij}=\xi$ for pairs involving the atomic mode and $1$ otherwise, $\sigma$ is the phase noise per interferometer arm and $p_d$ the dark-click probability. 

The ideal probabilities (bars in Fig.10(b) are close to $1/3$ in $B_0$, reflecting the equal populations, and peak at $p_{B_1,1}=\bra{W}\hat\rho\ket{W}=0.9915$ in $B_1$. The deviations from $1/3$ in $B_2$ and $B_3$ carry the information on the phases. With non-ideal detection ($\Gamma_m=\kappa$, i.e.\ $\eta_a=0.79$ and $\xi=0.993$, $\sigma=0.1$~rad, $p_d=10^{-3}$), $p_{B_1,1}$ decreases to $0.977$ and the apparent atomic population to $0.28$. The mapping rate has an optimum as shown in Fig.~10(c). A slow transfer loses the atomic excitation ($\eta_a<1$), whereas a fast transfer produces modes that no longer match the cavity photons ($\xi<1$). The best value, $p_{B_1,1}=0.987$, is reached at $\Gamma_m\simeq0.8\kappa$. The most demanding requirement is phase stability: $p_{B_1,1}$ drops to $0.935$ for $\sigma=0.3$~rad Fig.~12(d).
\subsection{Certification from sampled data}
The outcome $p_W\equiv p_{B_1,1}=\bra W\hat\rho\ket W$ is a witness of three-mode coherences. A state with no coherence between $\ket1$, $\ket2$ and $\ket3$ gives exactly $p_W=1/3$. Any state with coherence between at most two of the three modes gives $p_W\le2/3$; we confirmed the latter bound by maximizing $p_W$ over all such states, and it extends to their mixtures because $p_W$ is linear in $\hat\rho$. A value $p_W>2/3$ therefore certifies a genuine superposition of all three modes, i.e.\ a qutrit.

Figure~11(a) shows $p_W$ estimated from $M$ sampled copies. For the heralded state, the estimate stays near $0.99$ (ideal) and $0.98$ (non-ideal) for all $M$, whereas an incoherent mixture with the same populations gives $1/3$. Using the $3\sigma$ lower confidence bound of the estimate as shown in  Fig.~11(b). The bound exceeds $2/3$ in at least $95\%$ of repetitions from $M=24$ (ideal) and $M=32$ (non-ideal) copies, and reaches $0.88$ at $M=100$ with non-ideal detection. For the incoherent mixture, the bound never exceeds $2/3$.

\begin{figure}
\centering
\includegraphics[width=\linewidth]{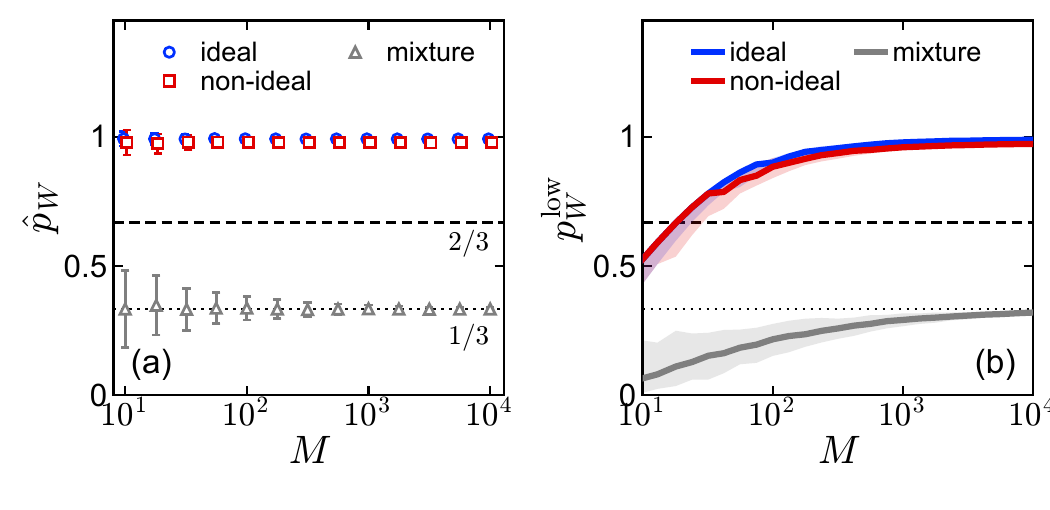}
\caption{Certification of the qutrit from sampled data. (a) Estimated witness $\hat p_W$ (mean and standard deviation over 400 repetitions) as a function of the number $M$ of copies measured in $B_1$, for ideal detection, non-ideal detection. (b) $3\sigma$ lower confidence bound $p_W^{\rm low}$ (Wilson score interval; median and $5$--$95\%$ range).}
\label{fig:q2c}
\end{figure}

\subsection{Reconstruction}
The full state is recovered by maximum-likelihood construction \cite{James2001,Hradil1997}from the counts in the four bases. We parametrize $\hat\rho=TT^\dagger/\mathrm{Tr}(TT^\dagger)$ with a lower-triangular $T$. We compare a naive reconstruction, which assumes ideal projectors, with a calibrated one that uses the detection model of Eq.~(\ref{eq:clicks}) with known $\eta_a$, $\xi$, $\sigma$ and $p_d$.

For $M=10^3$ copies per basis and non-ideal detection, the calibrated reconstruction reproduces every matrix element within about $0.03$, including the small imaginary parts that encode $\varphi'$, with fidelity $0.997$ as shown in Fig.~\ref{fig:q3}(a),(b). The infidelity decreases with $M$ in the same way as for ideal detection, from $2.5\times10^{-2}$ at $M=30$ to $1.1\times10^{-3}$ at $M=3\times10^4$  as shown in Fig.~\ref{fig:q3}(c). The naive reconstruction instead saturates at $1-\mathcal F\simeq7\times10^{-3}$: even with unlimited data it attributes the detection errors to the state and returns an atomic population of $0.28$ instead of $0.33$ and a purity of $0.970$ instead of $0.992$. The infidelity decreases more slowly than $1/M$.  The reconstructed angles are unbiased within their statistical errors Fig.~\ref{fig:q3}(d) at $M=10^3$, $\chi=0.957\pm0.013$, $\theta=1.579\pm0.032$, $\varphi=0.011\pm0.031$ and $\varphi'=-0.128\pm0.030$~rad, and the purity is $0.989\pm0.007$, compared with the true values $0.960$, $1.575$, $0.008$, $-0.138$~rad and $0.992$. 

\begin{figure}
\centering
\includegraphics[width=\linewidth]{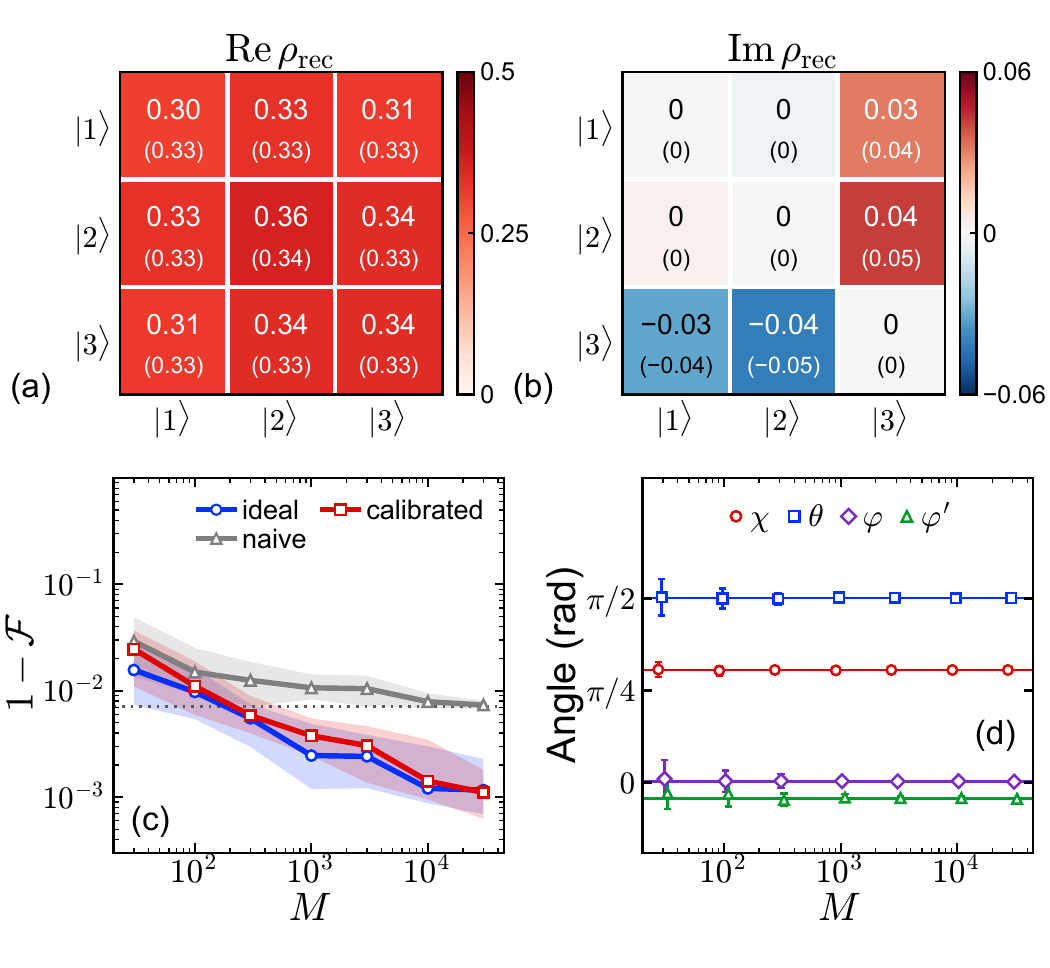}
\caption{Maximum-likelihood reconstruction of the qutrit. (a) Real and (b) imaginary parts of $\hat\rho$ reconstructed from one data set with $M=10^3$ copies per basis and non-ideal detection; true values are written in brackets. (c) Infidelity $1-\mathcal F$ with the true state as a function of $M$ for ideal detection, and for non-ideal detection. (d) Reconstructed angles and their true values.}
\label{fig:q3}
\end{figure}

\section{Application: qutrit quantum key distribution}
\label{sec:qkd}

Qutrits carry $\log_2 3\simeq1.58$ bits per photon and make quantum key distribution (QKD) more tolerant of noise than qubits \cite{BechmannPeres2000,Bourennane2001,Cerf2002}. Qutrit QKD has been demonstrated with entangled photons encoded in orbital angular momentum \cite{Groblacher2006} and with single photons from a quantum dot \cite{Halevi2024}. Here we show that the heralded qutrit of Sec.~\ref{sec:qutrit}, read out with the detection scheme of Fig.~9, supports the qutrit generalization of BB84, in which Alice and Bob each choose randomly between two mutually unbiased bases \cite{Bourennane2001,Cerf2002}.

\subsection{Encoding, error rate and key rate}

We use the bases $B_1$ and $B_2$ of Sec.~\ref{sec:qutrit}. Their six states $\ket{\psi^{(b)}_j}$ have equal weights and differ only in their relative phases, so Alice prepares every signal from the same heralded state,
\begin{equation}
\ket{\psi^{(b)}_j}=D_{b,j}\ket{\psi},\qquad D_{b,j}=\mathrm{diag}\!\left(1,e^{i\alpha^{(2)}_{b,j}},e^{i\alpha^{(3)}_{b,j}}\right),
\label{eq:qkd_enc}
\end{equation}
with an electro-optic phase modulator on path 2 and the phase of the Raman field that maps the atom onto path 3. The intrinsic phases $\varphi,\varphi'$ of Eq.~(\ref{eq:angles}) are absorbed into $D_{b,j}$ by calibration. The couplings $J$, $g$ and $\Delta_a$ stay fixed, and the random state choice is made entirely by $D_{b,j}$. Bob measures with the phase shifters and tritter as shown in Fig.~9(a).
With the transmitted weights $w_i=\eta_i\hat\rho_{ii}$ and the pairwise coherences $C_{ij}=|\hat\rho_{ij}|\,\xi_{ij}\,e^{-\sigma^2}/\sqrt{\hat\rho_{ii}\hat\rho_{jj}}$, the detection model of Eq.~(\ref{eq:clicks}) gives the quantum bit error rate (QBER)
\begin{equation}
Q=1-\frac{\sum_{i,j}\sqrt{w_iw_j}\,C_{ij}}{3\sum_i w_i}.
\label{eq:qkd_Q}
\end{equation}
For equal weights this reduces to $Q=\frac23(1-\bar C)$, where $\bar C$ is the mean of the three coherences; for small phase noise, $Q\simeq\frac23(\sigma^2+\epsilon_{\rm src})$, with $\epsilon_{\rm src}$ the loss of coherence of the source.

For channel transmission $T$, collection and detector efficiencies $\eta_c$, $\eta_d$ and dark-click probability $p_d$, the detection probability per herald is $P_{\rm det}=\eta_c\eta_dTS+3p_d$, with $S=\sum_iw_i$, and the observed QBER is $Q(T)=(Q_0\eta_c\eta_dTS+2p_d)/P_{\rm det}$, where $Q_0$ is Eq.~(\ref{eq:qkd_Q}). The entropic uncertainty relation for two MUBs \cite{Berta2010} bounds the information of an eavesdropper (Eve) by $h_3(e_1)$, which gives the secret key per herald \cite{Cerf2002,Sheridan2010}
\begin{equation}
K=\tfrac12P_{\rm det}\left\{q_1\left[\log_23-h_3(e_1)\right]-f\,h_3(Q)\right\},
\label{eq:qkd_K}
\end{equation}
with $h_3(x)=-x\log_2[x/2]-(1-x)\log_2(1-x)$, error-correction efficiency $f=1.16$, and the factor $\frac12$ comes from basis sifting. Here $q_1$ is the fraction of detections from single-excitation heralds and $e_1$ their error rate. Without errors from other sources, the key vanishes at $Q_{\rm th}=15.95\%$, compared with $11\%$ for qubit BB84.

Eve may perform any attack, and all errors, losses and dark counts are attributed to her. Multi-excitation heralds, whose fraction $\Delta=\sum_{n\ge2}P_n/\sum_{n\ge1}P_n$ scales as $\Omega^2$, are treated as a photon-number-splitting attack. Without decoys this gives the worst case $q_1=1-\Delta/P_{\rm det}$, $e_1=Q/q_1$ \cite{GLLP2004}. Because $P_n\propto\Omega^{2n}$, the drive amplitude itself serves as the decoy parameter \cite{Hwang2003,Lo2005,Wang2005}: two drive settings and a vacuum setting bound the single-excitation yield, giving $q_1\simeq1-\Delta$ and $e_1\simeq Q$ in the asymptotic limit. For finite blocks of $N$ heralds we use the bound of Ref.~\cite{Tomamichel2012} with $\varepsilon_{\rm sec}=10^{-10}$. An explicit intercept-resend attack is simulated in Fig.~\ref{fig:qkd1}(d), and the optimal cloning attack, built as an explicit quantum channel, is analyzed in Sec.~S6 of the Supplemental Material.

\begin{figure}
\centering
\includegraphics[width=\linewidth]{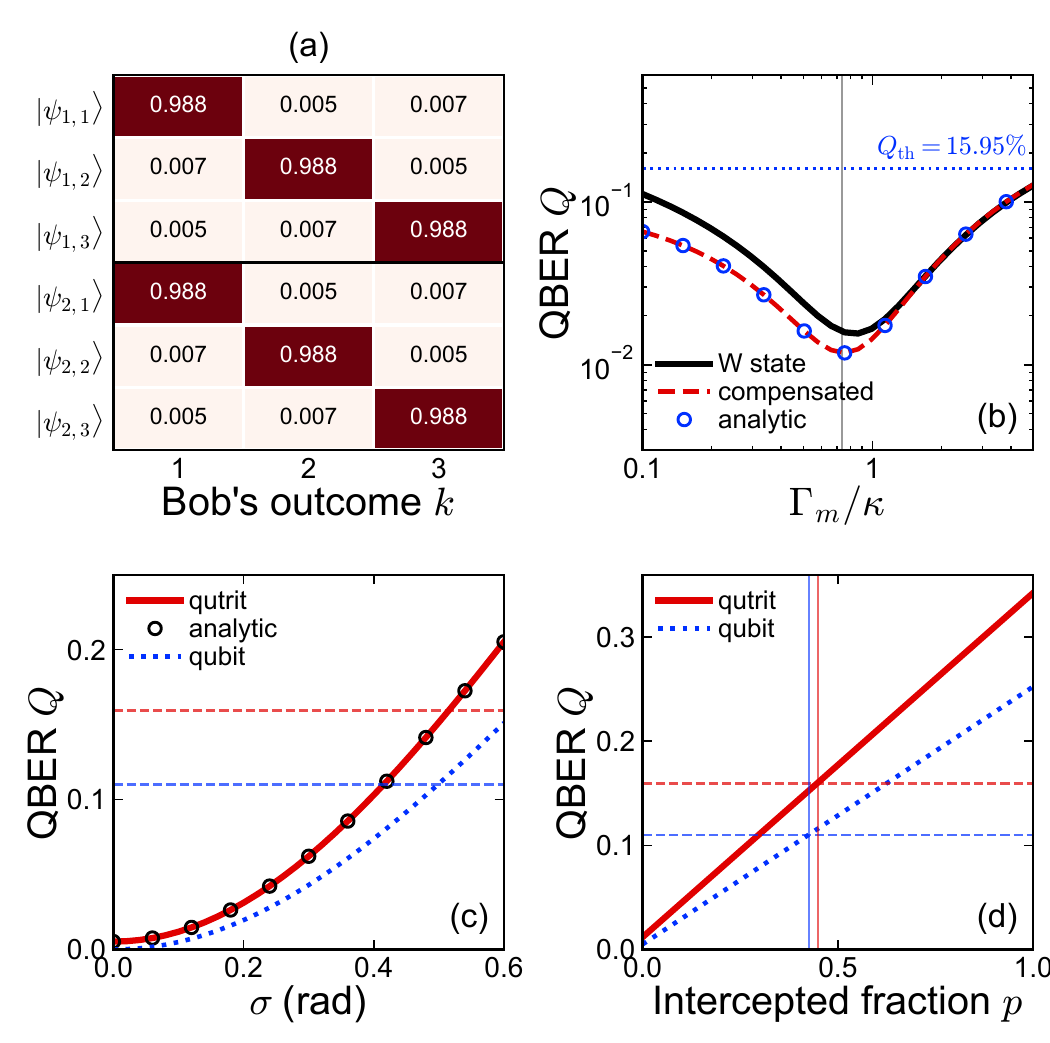}
\caption{Encoding, error budget and eavesdropping. (a) Bob's outcome probabilities in the matched basis for Alice's six states, all prepared from one heralded state by phase modulation (compensated source). (b) QBER vs.\ mapping rate for the W-state source (solid) and the compensated source (dashed). (c) QBER vs.\ phase noise for the qutrit (solid; circles: Eq.~(\ref{eq:qkd_Q})) and for qubit BB84 from the same source (dotted); dashed lines represent the thresholds. (d) QBER vs.\ the fraction $p$ of signals attacked by intercept-resend, simulated with the source state, for the qutrit (solid) and qubit (dotted).}
\label{fig:qkd1}
\end{figure}

\subsection{Results}
Figure~\ref{fig:qkd1}(a) shows that each of Alice's six states gives the correct outcome with probability $0.988$, with the errors spread almost evenly over the two wrong outcomes, so a symmetric error model applies. The QBER is lowest when the atomic and cavity photons share the same wave packet, $\Gamma_m\simeq\kappa-\gamma$ as shown in Fig.~\ref{fig:qkd1}(b). Pre-compensating the mapping loss lowers it from $1.6\%$ for the W state to $1.2\%$, and Eq.~(\ref{eq:qkd_Q}) agrees with the simulation. mostly  this $1.2\%$, $0.53\%$ comes from the source and $0.65\%$ from phase noise as in  Fig.~\ref{fig:qkd1}(c). The key survives up to $\sigma=0.52$~rad,  more than the  qubit  from the same source ($0.50$~rad). Figure~\ref{fig:qkd1}(d) makes the eavesdropper explicit. If Eve intercepts a fraction $p$ of the signals, measures them in a random basis and resends the state she found, each attacked signal is wrong with probability $0.343$, close to the ideal $1/3$. The QBER crosses $Q_{\rm th}$ at $p=0.45$, beyond which Alice and Bob abort; for qubit BB84 each attacked signal adds only $1/4$ and the key vanishes at $p=0.43$.

\begin{figure}
\centering
\includegraphics[width=\linewidth]{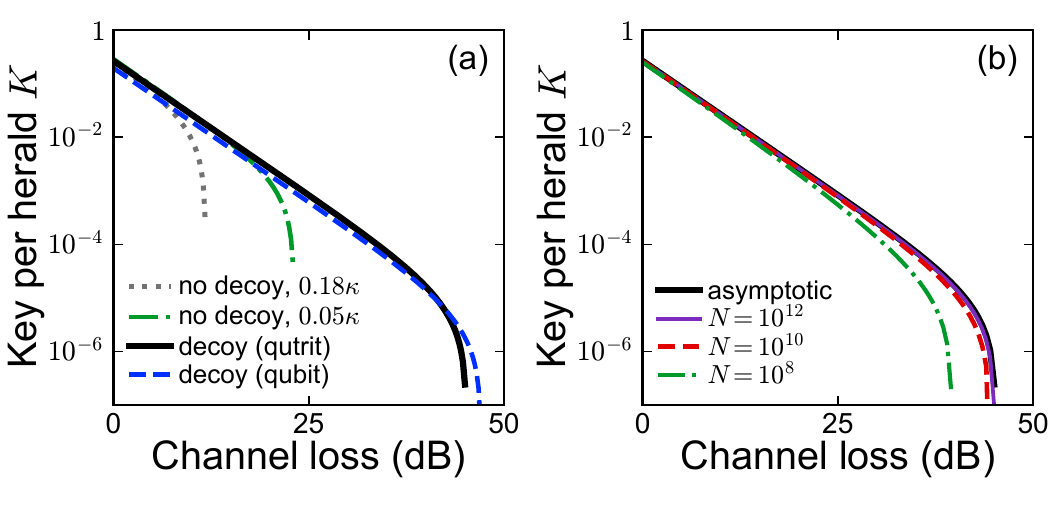}
\caption{Secret key per herald vs.\ channel loss. (a) Asymptotic key without decoys (worst case) at $\Omega=0.18\kappa$ (dotted) and $0.05\kappa$ (dash-dotted), with drive-modulation decoys (solid), and for qubit BB84 from the same device with decoys (dashed). (b) Finite key for blocks of $N=10^8$, $10^{10}$ and $10^{12}$ heralds ($\varepsilon_{\rm sec}=10^{-10}$) and the asymptotic limit.}
\label{fig:qkd2}
\end{figure}

Without decoys, the worst-case treatment of multi-excitation heralds limits the link to $11.8$~dB of channel loss at $\Omega=0.18\kappa$ and $23$~dB at $0.05\kappa$ Fig.~\ref{fig:qkd2}(a). Modulating the drive amplitude removes this limit and extends the reach to $45$~dB. Finite statistics reduce the reach only modestly, to $44.5$~dB for $N=10^{10}$ heralds and $39.5$~dB for $N=10^8$  as shown in Fig.~\ref{fig:qkd2}(b). With a herald rate of $\approx4.5\times10^6$~s$^{-1}$, this corresponds to secret key rates of $\approx1.2$~Mbit/s at zero loss and $\approx11$~kbit/s at $20$~dB  for $N=10^{10}$.

\begin{figure}
\centering
\includegraphics[width=\linewidth]{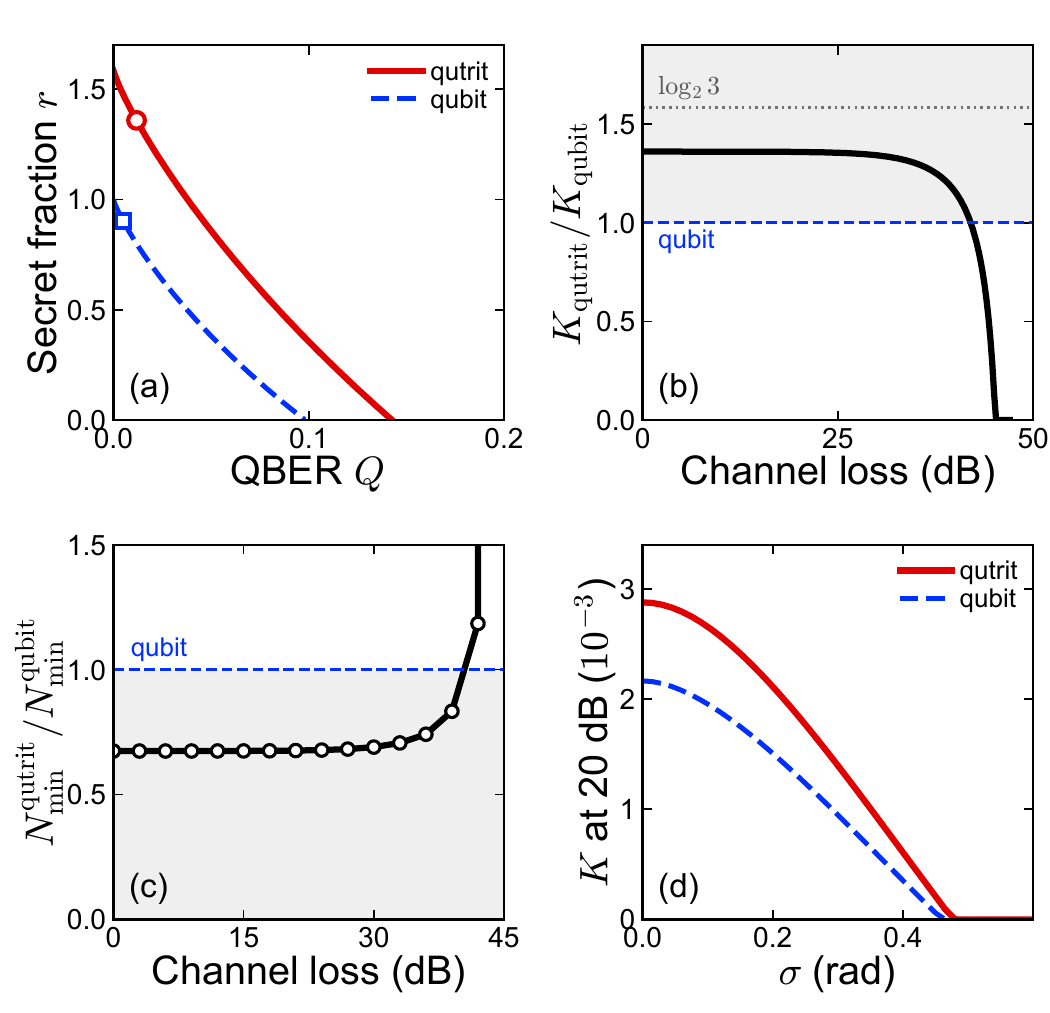}
\caption{Advantage of the qutrit over qubit BB84 from the same device. (a) Secret fraction per sifted detection, $r=\log_2d-(1+f)h_d(Q)$, vs.\ QBER for $d=3$ (solid) and $d=2$ (dashed); symbols: operating points of the source. (b) Ratio of the asymptotic key per herald (with decoys) vs.\ channel loss; dotted: ideal ratio $\log_23$. (c) Ratio of the minimum block sizes for a positive finite key ($\varepsilon_{\rm sec}=10^{-10}$). (d) Key per herald at $20$~dB vs.\ path phase noise. Grey: region where the qutrit is advantageous.}
\label{fig:qkd3}
\end{figure}

Figure~\ref{fig:qkd3} summarizes the advantage of qutrit over qubit. Each sifted detection carries $r=1.36$ secret bits for the qutrit against $0.90$ for the qubit, and the qutrit key survives up to a higher QBER as shown in Fig.~\ref{fig:qkd3}(a). Per herald, the qutrit yields $0.27$ secret bits at zero loss against $0.20$ for the qubit, a ratio of $1.36$ that stays constant up to about $30$~dB Fig.~\ref{fig:qkd3}(b). The ideal ratio $\log_23=1.58$ is not reached because the qutrit QBER is slightly larger. Above $\approx42$~dB the qubit is better, because three detectors collect more dark counts than two. The qutrit also needs about $32\%$ fewer heralds for a positive finite key up to $30$~dB, which is indicated in  Fig.~\ref{fig:qkd3}(c). It keeps its advantage under phase noise until both keys vanish at $\sigma\approx0.47$--$0.48$~rad in  Fig.~\ref{fig:qkd3}(d). Also, each photon attacked by intercept-resend reveals Eve with probability $1/3$ instead of $1/4$, which reflects in Fig.~\ref{fig:qkd1}(d).

\section{Conclusion and Discussions}  
In this work, we have investigated the generation of high-fidelity $W$ states in a driven-dissipative hybrid cavity-QED system comprising two phase-coupled optical cavities and a two-level atom interacting with cavity 1. By incorporating a controllable phase into the inter-cavity coupling, we have demonstrated that coherent phase engineering provides an effective means to controlling the interference between photon-hopping and atom-mediated excitation pathways. Within the weak-driving regime, we derived analytical expressions for the single-excitation amplitudes, their relative populations and phases, and the corresponding conditional $W$-state fidelity.

To further establish the experimental relevance of our proposal, we have outlined a detection and verification scheme that maps the cavity and atomic excitations onto accessible photonic modes. Pairwise interferometric measurements provide access to the populations and coherences of the specific state, enabling the reconstruction of its density matrix and the evaluation of the fidelity-based entanglement witness. This scheme offers a feasible route to experimentally verify the phase-controlled generation of genuine tripartite W-state entanglement.

Beyond the $W$ state generation, our model established that single excitation shared by the two cavities and the atom forms a mode qutrit whose populations and relative phases are controlled directly by the inter-cavity coupling, the atom-cavity coupling, and the hopping phase. The generated state is nearly pure, so the same setup acts as a tunable qutrit source. These results suggest that coupled-cavity QED systems can serve as compact, programmable sources of qutrits for higher-dimensional quantum information processing.
From an experimental perspective, the proposed scheme is compatible with cavity-QED and integrated photonic platforms in which coherent coupling strengths and effective coupling phases can be controlled. The use of the inter-cavity coupling phase as an independent control parameter offers a flexible route to quantum-state engineering without requiring additional driving fields or complicated pulse sequences. Beyond the present three-subsystem configuration, the underlying approach could be extended to larger coupled-cavity networks containing multiple quantum emitters, potentially enabling the preparation of multipartite $W$ states and the investigation of entanglement distribution in larger quantum systems. Such extensions may provide a pathway towards the scalability of phase-engineered quantum-state preparation in driven-dissipative architectures.

Finally, we have shown that the heralded qutrit is directly usable for quantum key distribution. The same source and detection scheme implement the qutrit generalization of BB84. The quantum bit error rate can be expressed in terms of source coherence, atom-to-photon mapping efficiency, wave-packet overlap, and phase noise. It is $1.2\%$ when the state-preparation protocol pre-compensates for the mapping loss, well below the qutrit security threshold of $15.95\%$. Also, the drive amplitude itself serves as a decoy parameter; this extends the tolerable channel loss from $11.8$~dB to $45$~dB, and finite-size effects reduce it only to $44.5$~dB for blocks of $10^{10}$ heralds. Compared with qubit BB84 from the same device, the qutrit yields about $36\%$ more secret key per heralded photon and requires about $30\%$ fewer heralds for a secure finite key up to $30$~dB of loss, while explicit intercept-resend and cloning attacks reproduce the expected security thresholds. These results identify coupled cavity-atom systems as compact sources for high-dimensional quantum communication.
\section{Acknowledgement}
S.K.V acknowledges the support from the National Quantum Mission (NQM), an initiative from the Department of Science and  Technology (DST), Ministry of Education, New Delhi, India.

A.M. thanks Dr Ramita Sarkar for her insightful discussion during the work.

\bibliography{my}

\end{document}


\title{Generation of High-Fidelity W-States and Qutrit Encoding for Quantum Key Distribution}
\author{Abhishek Mandal}
\author{Joy Ghosh}
\author{Sougato Bose}
\author{Maruthi Manoj Brundavanam}
\author{Shailendra K. Varshney}
\noaffiliation
\maketitle

\section{Weak-drive expansion and the equations of motion}
\label{app:expansion}

Write the Liouvillian as $\mathcal{L}=\mathcal{L}_0+\Omega\mathcal{V}$, with
\begin{eqnarray}
\mathcal{V}\hat\rho &=& -i[\hat V,\hat\rho], \qquad \hat V=\hat a_1+\hat a_1^\dagger, \nonumber\\
\mathcal{L}_0\hat X &=& -i\big(\hat H_0\hat X-\hat X\hat H_0^\dagger\big)
   +\sum_k\gamma_k\hat O_k\hat X\hat O_k^\dagger,
\label{eq:Lsplit}
\end{eqnarray}
where $\hat H_0=\hat H_{\rm eff}|_{\Omega=0}$. Inserting
$\hat\rho=\sum_{n}\Omega^n\hat\rho^{(n)}$ into $\mathcal{L}\hat\rho=0$ gives
\begin{equation}
\mathcal{L}_0\hat\rho^{(n)}=i[\hat V,\hat\rho^{(n-1)}],\qquad
\hat\rho^{(0)}=|00g\rangle\langle00g|,
\label{eq:hierarchy}
\end{equation}
with ${\rm Tr}\,\hat\rho^{(n\ge1)}=0$. Since $\mathcal{L}_0$ has the unique
stationary state $\hat\rho^{(0)}$, each order has a unique solution, and
$\hat\rho^{(n)}$ contains only blocks with $N+N'\le n$ excitations in the
ket and bra. Hence an $N$-excitation amplitude is $O(\Omega^N)$.

 $\hat\rho^{(1)}=|\psi\rangle\langle00g|+{\rm h.c.}$,
with $|\psi\rangle=c_{10g}|10g\rangle+c_{01g}|01g\rangle+c_{00e}|00e\rangle$
(amplitudes per unit drive). Because $\hat O_k|00g\rangle=0$ and
$\hat H_0|00g\rangle=0$, Eq.~(S2) reduces to $M\mathbf{c}=-\mathbf{e}_1$,
\begin{equation}
M=\begin{pmatrix} D_1 & Je^{i\Phi} & g\\ Je^{-i\Phi} & D_2 & 0\\ g & 0 & D_a\end{pmatrix},
\label{eq:Mmatrix}
\end{equation}
whose solution is
\begin{eqnarray}
c_{10g} &=& -\frac{D_2D_a}{\det M}, \qquad
c_{01g} \;=\; \frac{Je^{-i\Phi}D_a}{\det M}, \nonumber\\
c_{00e} &=& \frac{gD_2}{\det M}, \nonumber\\
\det M &=& D_1D_2D_a-J^2D_a-g^2D_2 .
\label{eq:firstorder}
\end{eqnarray}
This gives the ratios of Eq.~(12). Their phases,
Eq.~(14), follow from $\arg(-D_2)=\pi/2$ (for $\Delta_2=0$) and
$\arg(-D_a)=\pi/2+\arctan(2\Delta_a/\gamma)$.

 The $(1,1)$ block of Eq.~(S2) reads
$-i(M\hat\rho_{11}-\hat\rho_{11}M^\dagger)=i(|10g\rangle\langle\psi|-|\psi\rangle\langle10g|)$,
which, using $M|\psi\rangle=-|10g\rangle$, is solved uniquely by
$\hat\rho_{11}=|\psi\rangle\langle\psi|$. The heralded state is therefore
\begin{equation}
\hat\rho_{\rm cond}=\frac{\hat\Pi_1\hat\rho_{ss}\hat\Pi_1}{{\rm Tr}(\hat\Pi_1\hat\rho_{ss})}
=\frac{|\psi\rangle\langle\psi|}{\langle\psi|\psi\rangle}+O(\Omega^2).
\label{eq:rhocond}
\end{equation}

Restricting $\hat H_{\rm eff}$ to at most two excitations gives
\begin{eqnarray}
i\dot c_{00g}&=&\Omega c_{10g},\nonumber\\
i\dot c_{10g}&=&\Omega c_{00g}+D_1c_{10g}+Je^{i\Phi}c_{01g}+gc_{00e}\nonumber\\
 &&+\sqrt2\,\Omega c_{20g},\nonumber\\
i\dot c_{01g}&=&Je^{-i\Phi}c_{10g}+D_2c_{01g}+\Omega c_{11g},\nonumber\\
i\dot c_{00e}&=&gc_{10g}+D_ac_{00e}+\Omega c_{10e},\nonumber\\
i\dot c_{11g}&=&\Omega c_{01g}+gc_{01e}+(D_1+D_2)c_{11g}\nonumber\\
 &&+\sqrt2J\big(e^{i\Phi}c_{02g}+e^{-i\Phi}c_{20g}\big),\nonumber\\
i\dot c_{10e}&=&\Omega c_{00e}+(D_1+D_a)c_{10e}\nonumber\\
 &&+Je^{i\Phi}c_{01e}+\sqrt2\,gc_{20g},\nonumber\\
i\dot c_{01e}&=&gc_{11g}+(D_2+D_a)c_{01e}+Je^{-i\Phi}c_{10e},\nonumber\\
i\dot c_{20g}&=&\sqrt2\,(\Omega c_{10g}+gc_{10e}+Je^{i\Phi}c_{11g})+2D_1c_{20g},\nonumber\\
i\dot c_{02g}&=&\sqrt2\,Je^{-i\Phi}c_{11g}+2D_2c_{02g}.
\label{eq:ansatzEOM}
\end{eqnarray}
Without jumps, $|c_{00g}|^2$ decays at
$\Gamma_d=-2\Omega^2{\rm Im}\,c_{10g}=\Omega^2\sum_k\gamma_k|c_k|^2$, which
follows from $\mathbf{c}^\dagger M\mathbf{c}=-c_{10g}^*$. The jump term
returns this population to the vacuum, so the single-excitation amplitudes
are stationary and coincide with Eq.~(S4).

\section{Fidelity, entanglement and certification}
\label{app:fidelity}

 For a pure target the Uhlmann fidelity reduces to
$\mathcal{F}=\langle T|\hat\rho|T\rangle$. For the W-class target
$|T\rangle=\sqrt{t_1}|10g\rangle+\sqrt{t_2}e^{i\delta_1}|01g\rangle+\sqrt{t_3}e^{i\delta_2}|00e\rangle$,
Eq.~(S5) gives
\begin{equation}
\mathcal{F}N_m=\big|\sqrt{t_1}+\sqrt{t_2}\,m_2e^{-i\varepsilon_1}
+\sqrt{t_3}\,m_3e^{-i\varepsilon_2}\big|^2,
\label{eq:Fgeneral}
\end{equation}
 The phase mismatches of Eq.~(15) can be written
\begin{equation}
\varepsilon_1=\delta_1+\Phi+\frac{\pi}{2},\qquad
\varepsilon_2=\delta_2+\alpha,
\label{eq:eps}
\end{equation}
with $\cos\alpha=-\Delta_a/|D_a|$ and $\sin\alpha=\gamma/(2|D_a|)$. The bound
of Eq.~(19) follows from the triangle and Cauchy--Schwarz
inequalities; equality requires $\varepsilon_1=\varepsilon_2=0$ and $w_p=t_p$.

 For $A>0$ and complex $s$, $a$, $z$,
\begin{equation}
\max_{z}\frac{|s+az|^2}{A+|z|^2}=|a|^2+\frac{|s|^2}{A},
\label{eq:lemma}
\end{equation}
attained at $|z|=|a|A/|s|$ and $\arg z=\arg s-\arg a$.

 Tracing out party $r$ leaves
$w_r|00\rangle\langle00|+|\phi\rangle\langle\phi|$ with
$|\phi\rangle=\sqrt{w_p}|10\rangle+\sqrt{w_q}e^{i\varphi}|01\rangle$. Wootters'
formula then gives
\begin{equation}
C_{pq}=2\sqrt{w_pw_q},\qquad
\sum_{p<q}C_{pq}^2=2\Big(1-\sum_pw_p^2\Big)\le\frac43,
\label{eq:conc}
\end{equation}
with equality only for equal weights. For a mixed single-excitation state,
$C_{pq}=2|\rho_{pq}|$.

 The largest overlap of $|T\rangle$ with a product
state across the cut $p|\bar p$ is the largest eigenvalue of its reduced
state, $\max(t_p,1-t_p)$. By convexity every biseparable state obeys
 $\mathcal{F}\le\lambda_T$, so $\mathcal{W}=\lambda_T-\mathcal{F}<0$
certifies genuine tripartite entanglement; $\lambda_T=2/3$ for the W state.

\section{Equal-weight targets (Cases A and B)}
\label{app:equal}

For $t_p=1/3$, equal populations require $m_2=m_3=1$, i.e.
$J=|D_2|=\kappa/2$ and $g=|D_a|=\sqrt{\Delta_a^2+\gamma^2/4}$. Then
\begin{eqnarray}
\mathcal{F}&=&\tfrac19\big|1+e^{-i\varepsilon_1}+e^{-i\varepsilon_2}\big|^2 \nonumber\\
&=&\frac{3+2\cos\varepsilon_2+4\cos\frac{\varepsilon_2}{2}
\cos\!\big(\varepsilon_1-\frac{\varepsilon_2}{2}\big)}{9}.
\label{eq:Fequal}
\end{eqnarray}
For Case A ($\delta_1=\delta_2=0$), $\varepsilon_1=0$ ($\Phi=-\pi/2$) gives
Eq.~(26). The maximum over $\Phi$ is at $\varepsilon_1=\varepsilon_2/2$,
$\mathcal{F}_{\max}=(1+2\cos\frac{\varepsilon_2}{2})^2/9$, and
$\mathcal{F}\ge\mathcal{F}_0$ holds within
\begin{equation}
|\Phi-\Phi^*|\le\arccos\!\Big[1-\frac{9(\mathcal{F}_{\max}-\mathcal{F}_0)}{4\cos(\varepsilon_2/2)}\Big].
\label{eq:tolerance}
\end{equation}

 With $z=e^{-i\delta_1}r_2$,
$s=1+m_3e^{-i\varepsilon_2}$ and $A=1+m_3^2$, one has
$\mathcal{F}=|s+z|^2/[3(A+|z|^2)]$, and Eq.~(S9) gives
\begin{equation}
\mathcal{F}^{\max}(m_3)=\frac23\Big[1+\frac{m_3\cos\varepsilon_2}{1+m_3^2}\Big].
\label{eq:Fmaxm3}
\end{equation}
For $\cos\varepsilon_2>0$ ($\Delta_a<0$ when $\delta_2=0$) the maximum is at
$m_3=1$:
\begin{eqnarray}
\mathcal{F}^*&=&\frac{2+\cos\varepsilon_2}{3},\qquad
J^*=\frac{|D_2|}{\cos(\varepsilon_2/2)},\nonumber\\
\Phi^*&=&-\delta_1-\frac{\pi}{2}+\frac{\varepsilon_2}{2},
\label{eq:Fstar}
\end{eqnarray}
which exceeds Eq.~(26) by $(1-\cos\varepsilon_2)/9$. For
$\cos\varepsilon_2\le0$, $\mathcal{F}\le2/3=\lambda_T$ for every $(J,g,\Phi)$,
so the target cannot be certified.

 $\mathcal{F}=1$ requires
$\varepsilon_1=\varepsilon_2=0$, i.e. $\delta_2=-\alpha$ in Eq.~(S8):
\begin{equation}
\Delta_a^*=\frac{\gamma}{2}\cot\delta_2,\qquad
g^*=|D_a|=\frac{\gamma}{2|\sin\delta_2|},
\label{eq:atomphase}
\end{equation}
for $\delta_2\in(-\pi,0)$. Phases $\delta_2\in(0,\pi)$ are unreachable because ${\rm Im}(-D_a)=\gamma/2>0$.

\section{Weighted W-class targets (Case C)}
\label{app:weighted}

Matching $w_p=t_p$ requires
\begin{equation}
J=\sqrt{\frac{t_2}{t_1}}\,|D_2|,\quad
g=\sqrt{\frac{t_3}{t_1}}\,|D_a|,\quad
\Phi=-\delta_1-\frac{\pi}{2},
\label{eq:Cdesign}
\end{equation}
so the phasor lengths in Eq.~(17) become $t_p$, and with
$\varepsilon_1=0$,
\begin{equation}
\mathcal{F}_C=\big|t_1+t_2+t_3e^{-i\varepsilon_2}\big|^2
=1-2t_3(1-t_3)(1-\cos\varepsilon_2).
\label{eq:FC}
\end{equation}

 With $s=\sqrt{t_1}+\sqrt{t_3}\,m_3e^{-i\varepsilon_2}$,
$A=1+m_3^2$, $a=\sqrt{t_2}\,e^{-i\delta_1}$ and $z=r_2$, Eq.~(S9) gives
\begin{equation}
\mathcal{F}_C^{\max}(m_3)=t_2+\frac{t_1+t_3m_3^2+2km_3}{1+m_3^2},\quad
k=\sqrt{t_1t_3}\cos\varepsilon_2.
\label{eq:FCmax}
\end{equation}
For $k>0$ the unique maximum is at
\begin{equation}
m_3^*=\frac{(t_3-t_1)+\sqrt{(t_3-t_1)^2+4k^2}}{2k},
\label{eq:m3star}
\end{equation}
which reduces to $\sqrt{t_3/t_1}$ at $\varepsilon_2=0$ and to $1$ for
$t_1=t_3$. For $k\le0$, $\mathcal{F}_C\le1-\min(t_1,t_3)\le\lambda_T$, so the
target cannot be certified.
\section{Detection and verification}
\label{app:detection}

 After the mapping, the heralded state is a single photon
shared among three modes,
$\hat\rho_{\rm out}=\sum_{pq}R_{pq}\hat b_p^\dagger|0\rangle\langle0|\hat b_q$.
Combining modes $p$ and $q$ on a 50:50 beam splitter, with a phase $\alpha$ on
mode $q$, and using $\langle\hat b_p^\dagger\hat b_q\rangle=R_{pq}^*$ gives
\begin{equation}
P_\pm^{pq}(\alpha)=\frac{R_{pp}+R_{qq}}{2}\pm|R_{pq}|\cos(\beta_{pq}-\alpha),
\label{eq:app_fringe}
\end{equation}
with $\beta_{pq}=\arg R_{pq}$, i.e.\ Eq.~(36). The photon
interferes with itself only if it is coherently shared between the two paths;
an incoherent mixture gives a flat fringe at $(R_{pp}+R_{qq})/2$. The fringe
amplitude gives $|R_{pq}|$ and its position gives $\beta_{pq}$; the two
settings $\alpha=0$ and $\pi/2$ give ${\rm Re}\,R_{pq}$ and ${\rm Im}\,R_{pq}$,
which is how $\beta_{pq}$ in Fig.~10(b) is obtained.

 For a target
$|T\rangle=\sum_p\sqrt{t_p}\,e^{i\varsigma_p}|p\rangle$
[Eq.~(12), with $\varsigma=(0,\delta_1,\delta_2)$],
\begin{eqnarray}
\mathcal{F}&=&\sum_pt_pR_{pp}+\sum_{p<q}\sqrt{t_pt_q}\,X_{pq},\nonumber\\
X_{pq}&=&P_+^{pq}-P_-^{pq}\big|_{\alpha=\varsigma_p-\varsigma_q},
\label{eq:app_F}
\end{eqnarray}
so one setting per pair, fixed by the target phases, is sufficient. For the
symmetric W state all settings are $\alpha=0$ and Eq.~(S21)
reduces to Eq.~(38).

 Since $R_{pq}\propto c_pc_q^*$, the phases follow from
Eq.~(14):
\begin{eqnarray}
\beta_{12}&=&\Phi+\frac{\pi}{2}+\arctan\frac{2\Delta_2}{\kappa},\nonumber\\
\beta_{13}&=&\frac{\pi}{2}+\arctan\frac{2\Delta_a}{\gamma},\nonumber\\
\beta_{23}&=&\beta_{13}-\beta_{12}.
\label{eq:app_beta}
\end{eqnarray}
The cavity-2 amplitude is reached only through the hopping, which imprints
$e^{-i\Phi}$, and its response on resonance adds $\pi/2$; hence $\beta_{12}$
follows $\Phi$ with unit slope. The atom is excited by cavity 1 alone, so
$\beta_{13}$ is the atomic phase lag $\varepsilon_2$ (for $\delta_2=0$) and does
not depend on $\Phi$. The slope $\partial\beta_{12}/\partial\Phi=1$ involves
only phase differences and is therefore independent of the calibration of the
interferometer.

 For $J=|D_2|$ and $g=|D_a|$, the fidelity
follows Eq.~(27): it is maximal at $\Phi^*=-\pi/2+\varepsilon_2/2$
and minimal at $\Phi^*+\pi$, where the cavity-2 component has the opposite
sign. The coupling phase changes only the phases of the coherences, while
their moduli are set by $|r_2|=J/|D_2|$ and $|r_3|=g/|D_a|$.

\section{Explicit eavesdropping attacks}
\label{app:eve}
\begin{figure}
\centering
\includegraphics[width=\linewidth]{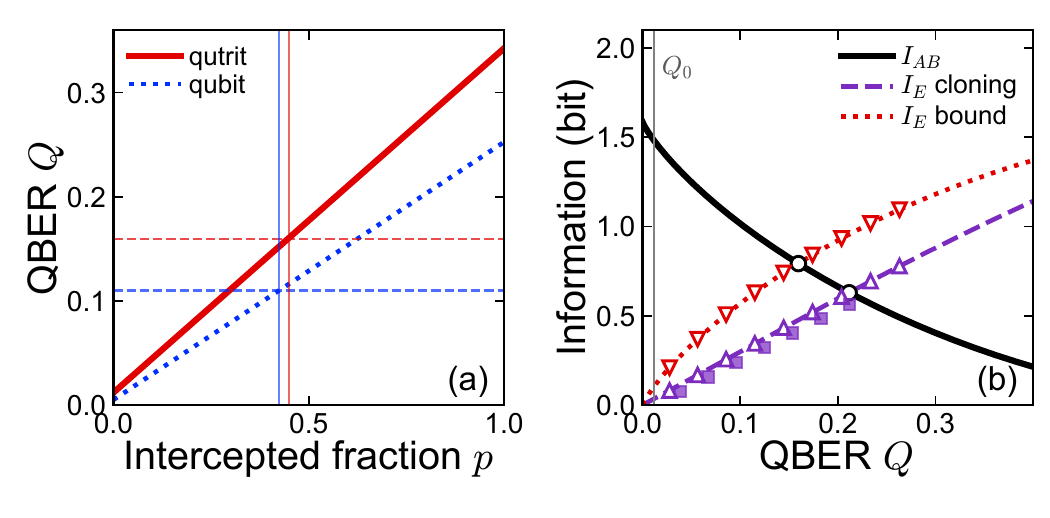}
\caption{Eavesdropping made explicit.
(a) QBER vs.\ the fraction $p$ of heralded signals attacked by
intercept-resend. Dashed lines indicates the security thresholds and the vertical
lines for the attack fraction at which the key vanishes.
(b) Mutual information between Alice and Bob, $I_{AB}=\log_2 3-h_3(Q)$ (solid),
and Eve's information for the optimal individual (cloning) attack (dashed) and
for the general bound $h_3(Q)$ used for the key rate (dotted). Up-triangles show Eve's
information with the square-root measurement and down-triangles her Holevo
information, both for ideal states. Squares show Eve's information when the
attack acts on the real transmitted states of the source.}
\label{fig:qkdA}
\end{figure}

Eve measures a fraction $p$ of the signals in a randomly chosen basis $b_E\in\{1,2\}$
and resends the ideal state of her outcome. We simulate this with the actual
transmitted state, i.e.\ $\hat\rho$ with the detection factors of Eq.~(41) of the main text. When her basis is
wrong (probability $\tfrac12$), Bob's outcome is uniformly random and wrong with
probability $\tfrac23$. Each attacked signal therefore adds an error with
probability $\tfrac13$; with phase noise included the simulated value is
$0.343$. The QBER grows as $Q(p)=(1-p)Q_0+pQ_{\rm IR}$
[Fig.~S1(a), shown also in Fig.~12(d) of the main text], and the key vanishes once $p\ge0.45$. For qubit BB84
from the same source each attacked signal adds an error with probability
$\tfrac14$, and the key vanishes at $p=0.43$. The qutrit thus forces Eve to
reveal herself more strongly per intercepted photon (33\% vs.\ 25\%
error). If Eve intercepts more than 45\% of the photons, the QBER exceeds the
threshold and Alice and Bob abort. If she intercepts less, the errors she causes
are included in $Q$, and privacy amplification removes what she learned.

For individual attacks, the optimal strategy against the two-basis protocol is
an asymmetric cloner \cite{Cerf2002,Fuchs1997}. It gives Eve the fidelity
\begin{equation}
F_E=\frac{F+(d-1)(1-F)}{d}+\frac{2}{d}\sqrt{(d-1)F(1-F)},
\end{equation}
with $F=1-Q$,
and the information $I_E=\log_2 d-h_d(1-F_E)$. Figure~S1(b)
compares this with $I_{AB}=\log_2 d-h_d(Q)$. The curves cross at $Q=21.1\%$,
reproducing the known value for qutrits \cite{Cerf2002}; our code gives
$14.7\%$ for qubits, the BB84 value of Ref.~\cite{Fuchs1997}. The bound $h_d(Q)$
used in the main text is stricter: it covers general (coherent) attacks and
crosses $I_{AB}$ at $15.95\%$. At our operating QBER, $Q_0=1.18\%$, Alice and
Bob share $I_{AB}=1.48$~bit per sifted detection. Eve holds at most
$0.035$~bit with the optimal individual attack and at most $0.105$~bit under
the general bound. Privacy amplification removes the latter, leaving the
secret fraction of Eq.~(44) of the main text.

To check these bounds with Eve inside the model, we construct the attack as a
quantum channel. Eve's isometry is
\begin{equation}
V|\psi\rangle_B=\sum_{m,n=0}^{2}a_{mn}\,X^mZ^n|\psi\rangle_B\,|e_{mn}\rangle_E,
\label{eq:qkd_iso}
\end{equation}
where $X$ and $Z$ are the shift and clock operators of basis $B_1$ (so that $XZ$
is diagonal in $B_2$) and $\langle e_{mn}|e_{m'n'}\rangle=\delta_{mm'}\delta_{nn'}$.
This family of attacks contains the optimal cloner \cite{Cerf2002}.
Bob receives the channel $\sum_{mn}|a_{mn}|^2X^mZ^n\rho\,(X^mZ^n)^\dagger$. Eve keeps her nine-dimensional ancilla until the bases are
announced, then measures it.
We optimize the nine weights $|a_{mn}|^2$ numerically to maximize Eve's
information at a fixed QBER in both bases.

For ideal states, Eve's information with the square-root measurement reproduces
the analytic cloning curve to three decimals. It crosses $I_{AB}$ at
$Q=21.15\%$, against $21.13\%$ analytically. Her Holevo information, the most
she could extract with a collective measurement, coincides with the bound
$h_3(Q)$ and crosses $I_{AB}$ at $15.98\%$. The bound used for the key rate is
thus tight for this attack.
Applied to the real transmitted states of the source, the same attack gives
Eve slightly less information than these bounds at every QBER, as shown in squares in Fig.~S1(b). Without an attack, Eve's information is
zero, although the bound charges her with the 1.18\% intrinsic error. The key
rates of Sec.~VII of the main text are therefore conservative for the actual
source.

\bibliography{my}